\documentclass[12pt]{article}
\usepackage{graphicx} 
\usepackage{amsmath,amsthm,amssymb,mathrsfs}

\usepackage{caption}
\usepackage{float}
\usepackage{subcaption}
\usepackage{setspace}
\usepackage{mathptmx}
\usepackage{xcolor}
\usepackage{multirow}
\usepackage{url} 
\usepackage[T1]{fontenc}
\usepackage{titlesec}
\usepackage{xcolor,colortbl}
\usepackage{microtype}
\usepackage{color}
\usepackage{bm}
\usepackage{hyphenat}

\newtheorem{theorem}{Theorem}

\newtheorem{remark}{Remark}
\newtheorem{problem}{Problem}
\begin{document}

\title{Simultaneous Measurement of Non-Commuting Observables: A Polynomial Matrix Programming Approach}

\author{Wen Liu and Hendra I Nurdin\\
School of Electrical Engineering and Telecommunications\\
University of New South Wales (UNSW), Sydney, NSW 2052.\\
\texttt{Email:} wen.liu7@unsw.edu.au, h.nurdin@unsw.edu.au}

\date{}

\maketitle

\begin{abstract}
In quantum metrology, determining the physically realizable precision limit for the simultaneous measurement of non-commuting observables remains a fundamental challenge. The problem is non-convex in nature and convex relaxations to compute a bound for the measurement error have been developed. However, such bounds can be conservative and are in general not physically achievable. To overcome this shortcoming of convex relaxations, this paper mathematically formulates the search for the optimal measurement, described by a positive operator-valued measure, as a polynomial matrix programming problem, and proposes a novel algorithmic framework that integrates operator joint optimization-assisted iterative rank minimization with a bisection search mechanism. By introducing a residual absorption matrix, the algorithm establishes a high-quality starting point for the non-convex optimization, which is subsequently fed into a dual-structure algorithm featuring an outer bisection search and inner targeted null-space penalization to suppress redundant eigenvalues. The proposed framework is evaluated across four test quantum states. Numerical results demonstrate that this framework constructs physically realizable measurement schemes that provide tight achievable bounds on the minimum measurement error, and numerically certifies that in several cases the convex relaxation bounds are actually tight, thereby yielding the globally optimal measurement.
\end{abstract}

\section{Introduction}
\label{sec:introduction}

In quantum information science and quantum metrology, a frequent requirement is to simultaneously extract information about multiple physical quantities from a single quantum system \cite{helstrom1969, holevo2011, paris2009, giovannetti2011, pezze2018}. In such tasks, improving the overall measurement precision is fundamentally constrained by intrinsic quantum mechanics \cite{braunstein1994, szczykulska2016, albarelli2020}. In particular, when the physical quantities of interest correspond to non-commuting observables, we encounter a profound roadblock: the Heisenberg uncertainty principle \cite{busch2007, heinosaari2016}. This principle dictates that two or more incompatible observables cannot be simultaneously measured with arbitrary precision on a single copy of a quantum state. Therefore, a central challenge is how to design a physically realizable simultaneous measurement scheme that achieves the optimal approximation error balance among multiple incompatible observables.

The theoretical exploration of the simultaneous measurement of non-commuting observables and the associated error-disturbance tradeoff spans several decades. Early foundational works, such as the classic study of joint measurements for conjugate observables \cite{arthurs1965}, laid the groundwork for quantifying simultaneous measurement errors. Subsequently, researchers further expanded this field, rigorously defining uncertainty relations and the physical bounds of measurement errors under joint measurements \cite{busch1987, ozawa2004, busch2013}. In recent years, as quantum estimation theory has matured, efforts have increasingly focused on converting the approximation errors of multiple non-commuting operators into optimizable mathematical metrics \cite{watanabe2011, demkowicz2020}. 

To strictly quantify this precision tradeoff, we must look at how a simultaneous measurement is actually executed. The procedure elegantly splits into a quantum domain and a classical domain. First, a single generalized measurement, described by a positive operator-valued measure (POVM) $\mathcal{M} = \{M_i\}_{i=1}^m$, is performed on the quantum state $\rho$. This extracts the physical information and yields a classical measurement outcome $i$ with probability $p_i = \mathrm{Tr}(\rho M_i)$. At this point, the quantum physical measurement is completed. Next, in the classical post-processing stage, an estimate for the expected values of the $n$ incompatible observables $X_1,\ldots,X_n$ is furnished based solely on this recorded classical outcome $i$. This is exactly where a classical decoding matrix $F \in \mathbb{R}^{m \times n}$ comes into play. It mathematically assigns a set of real classical decoding coefficients $f_j(i)$ to each outcome $i$. By mapping these coefficients back to the operator space, one can construct a linear approximation estimator $R_j = \sum_{i=1}^m f_j(i) M_i$ for each target observable $X_j$. Therefore, finding the simultaneous measurement limit essentially boils down to jointly optimizing both the physical measurement apparatus (the POVM $M_i$) and the data processing strategy (the decoding matrix $F$).

Since the estimator $R_j$ inherently involves the multiplication of the decoding variables and the POVM elements, directly optimizing this error metric leads to a notoriously non-convex polynomial programming problem. Against this backdrop, Chen {\em et al} recently achieved advances \cite{chen2024, chen2024supp}. Rather than wrestling with the non-linear coupling between $M$ and $F$ directly, they defined a weighted mean-squared approximation error matrix $Q$ and introduced a positive semidefinite (PSD) physical boundary constraint \cite{chen2024, watrous2018}:
\begin{equation}
    \begin{bmatrix} I_d & R^\dagger \\ R & S \end{bmatrix} \ge 0,
    \label{eq:intro_psd}
\end{equation}
subject to $ (S)_{jk} = (S)_{kj} = (S)_{jk}^\dagger, \forall j,k$ and $R_j = R_j^\dagger, \forall j$. Leveraging this scheme, they successfully relaxed the highly non-convex physical problem into a convex semidefinite programming (SDP) framework. This approach provided a systematic computational tool for evaluating a bound for simultaneous measurement errors.

While Chen {\em et al}'s pure SDP method is mathematically elegant and yields optimal analytical bounds in specific scenarios (like pure states), it exposes a critical physical limitation when dealing with general states. Specifically, the bound obtained are not tight in general and can be very conservative. In general the bound cannot be realized by any finite-dimensional POVM representing a measurement. In other words, the theoretical precision limits predicted by pure SDP are in general unattainable in physical experiments.

To bridge this physical gap and determine the physically realizable simultaneous measurement error limit, this paper proposes a polynomial matrix programming (PMP) framework and reformulates the joint search for the optimal POVM and classical decoding coefficients as a rank-constrained optimization problem (RCOP). Compared with existing convex relaxations \cite{chen2024} and standard rank-constrained optimization techniques \cite{sun2017, sun2018}, the core theoretical and algorithmic contributions of this work are fourfold:
\begin{enumerate}
    \item \textbf{Exact Dual-Matrix RCOP Equivalence:} Building on the PMP formulation in Theorem~\ref{thm:pmp_equiv} and following the rank-constrained matrix-lifting method established in Ref.~\cite{nurdin2009}, we show in Theorem~\ref{thm:rcop_equiv} the exact mathematical equivalence between our non-convex simultaneous measurement PMP problem and a structured RCOP over two real symmetric lifted matrices $(W_1, W_2)$.
    \item \textbf{High-Quality Starting Point for Rank Reduction:} Because non-convex rank minimization algorithms are locally iterative, their convergence critically depends on the quality of the initial point; starting from a raw SDP solution often leads to solver stalling or failure to reach the low-rank manifold. By integrating trace minimization with alternating operator optimization and outer-product reconstruction (Phases 1--4), our framework systematically constructs a high-quality starting point (seed), which significantly improves the success of the subsequent rank reduction.
    \item \textbf{Null-Space Insulated Residual Absorption Mechanism:} To prevent numerical deadlocks during the starting-point construction, we introduce a residual absorption matrix $\Delta$ (satisfying $\Delta \mathbb{J} = 0$) to absorb residuals during the alternating optimization without affecting the physical estimator or the final numerical results.
    \item \textbf{Penalty-Free Bisection-Projection Dual Architecture:} Standard iterative rank minimization (IRM) \cite{sun2017} minimizes a weighted sum of the objective function and a rank-penalty trace term, which is sensitive to penalty tuning and can sacrifice objective accuracy at large weights. Initialized by our rank-feasible starting seed (which provides a certified upper bound $\mathcal{E}_{\text{seed}}$), our Phase 5 dual structure couples an outer bisection search with inner pure null-space projections, eliminating penalty weight tuning and confining the true minimum physical error $\mathcal{E}^*$ between the convex relaxation bound $\mathcal{E}_{\text{SDP,2}}$ and the physically realizable bound $\mathcal{E}_{\text{IRM with Bisection}}$, and allowing $\mathcal{E}_{\text{IRM with Bisection}}$ to approach $\mathcal{E}^*$.
\end{enumerate}

The remainder of this paper is organized as follows: Section~2 introduces the mathematical formulation for the simultaneous measurement of non-commuting observables, the PMP equivalence, and the lifted RCOP model; Section~3 elaborates on each stage of the proposed six-stage algorithmic framework; Section~4 presents numerical evaluations across four different quantum states---including Eq.~(19) from Ref.~\cite{chen2024}, the four-dimensional mixed state S4.A in Ref.~\cite{chen2024supp}, a parameterized pure state, and a multiparameter estimation example in Refs.~\cite{nurdin2024a, nurdin2024b}; Section~5 concludes the paper.

\section{Theoretical framework and problem formulation}

\subsection{Simultaneous Measurement of Non-Commuting Observables and Error Formulation}
\label{subsec:problem_formulation}

Consider a $d$-dimensional quantum system prepared in a known quantum state $\rho \in \mathbb{C}^{d \times d}$ ($\rho = \rho^\dagger \ge 0, \mathrm{Tr}(\rho) = 1$), and let $\{X_j\}_{j=1}^n \subset \mathbb{C}^{d \times d}$ denote a set of $n$ target Hermitian observables. When these target observables commute with each other ($[X_j, X_k] = 0$), they share a common eigenbasis and can be measured simultaneously with zero approximation error via a single projective measurement. However, in general quantum information tasks, the target observables are mutually incompatible ($[X_j, X_k] \neq 0$), rendering exact simultaneous projective measurement physically impossible.

To approximate a set of incompatible observables $\{X_j\}_{j=1}^n$ on a single copy of the quantum state $\rho$, a generalized POVM $\mathcal{M} = \{M_i\}_{i=1}^m$ combined with classical post-processing decoding coefficients $\{f_j(i)\}$ is implemented \cite{chen2024}. Physically, by Naimark's dilation theorem \cite{holevo2011, watrous2018}, performing a generalized POVM on $\rho$ is equivalent to coupling the system with an ancillary quantum state and performing a joint projective measurement on the extended Hilbert space. Upon obtaining measurement outcome $i$ with probability $p_i = \mathrm{Tr}(\rho M_i)$, the classical decoder assigns a real value $f_j(i) \in \mathbb{R}$ as the estimate for observable $X_j$, which maps back to the operator space as a linear estimator $R_j = \sum_{i=1}^m f_j(i) M_i$. All $R_j$ are linear combinations of the same commutative POVM elements, they serve as mutually compatible operator approximations to the incompatible target observables $X_j$ \cite{busch2007, heinosaari2016}. Nevertheless, this approximation approach is subject to two fundamental limitations: first, due to the non-commutativity $[X_j, X_k] \neq 0$, replacing observables $X_j$ with compatible estimators $R_j$ incurs an unavoidable quantum joint-measurement uncertainty relations \cite{arthurs1965, ozawa2004, watanabe2011}; second, the optimal POVM $\{M_i\}$ and decoding coefficients $\{f_j(i)\}$ generally depend on the underlying state $\rho$.

To quantify the optimal precision tradeoff while respecting physical measurement validity, the discrepancy between the target observables $\{X_j\}$ and their estimators is characterized by the $n \times n$ Hermitian approximation error matrix $Q \in \mathbb{C}^{n \times n}$, whose $(j,k)$-th element is defined as $Q_{jk} = \mathrm{Tr}\left[ \rho \sum_{i=1}^m (f_j(i)I_d - X_j) M_i (f_k(i)I_d - X_k) \right]$ \cite{chen2024}. Following the exact error matrix formulation established in Ref.~\cite{chen2024}, the optimal simultaneous measurement problem is formalized as follows:

\begin{problem}[Simultaneous Measurement Error Minimization]
\label{prob:sim_measurement}
\normalfont
Given a quantum state $\rho \in \mathbb{C}^{d \times d}$, a set of $n$ incompatible target observables $\{X_j\}_{j=1}^n \subset \mathbb{C}^{d \times d}$, and a positive semidefinite weight matrix $W \in \mathbb{R}^{n \times n} > 0$, find an optimal POVM measurement scheme $\mathcal{M} = \{M_i\}_{i=1}^m \subset \mathbb{C}^{d \times d}$ and a set of real decoding coefficients $\{f_j(i)\}$, where $f_j(i)$ assigns an estimated value $R_j = \sum_{i=1}^m f_j(i) M_i$ to the target observable $X_j$ upon obtaining the measurement outcome $i$, such that the total weighted mean-squared approximation error (WMSAE):
\begin{equation}
\mathcal{E} = \mathrm{Tr}(WQ) =\sum_{j=1}^n \sum_{k=1}^n w_{jk} Q_{kj}, \label{eq:approx-error}
\end{equation}
is minimized, where the elements of the $n \times n$ Hermitian error matrix $Q$ and the physical POVM constraints are given by
\begin{align}
Q_{jk} = \mathrm{Tr}\left[ \rho \sum_{i=1}^m f_j(i) M_i f_k(i) \right] - \mathrm{Tr}(\rho R_j X_k) - \mathrm{Tr}(\rho X_j R_k) + \mathrm{Tr}(\rho X_j X_k), \label{eq:p1_qjk}
\end{align}
and
\begin{subequations}
\label{eq:problem1_formulation}
\begin{gather}
    \mathrm{s.t.} \quad M_i = M_i^\dagger \ge 0, \label{eq:p1_psd} \\
    \sum_{i=1}^m M_i = I_d, \label{eq:p1_completeness}
\end{gather}
\end{subequations}
with $I_d$ denoting the $d$-dimensional identity matrix. That is, given the cost \eqref{eq:approx-error}, the problem of optimal simultaneous measurement of $X_1,\ldots,X_n$ is the optimization problem:
\begin{equation}
 \mathcal{E}^* = \min_{\mathcal{M}, \{f_j(i)\}} \mathcal{E} \label{eq:optimal-measurement}
\end{equation}
subject to the constraints \eqref{eq:problem1_formulation}. 
\end{problem}

Problem~\ref{prob:sim_measurement} formulates the fundamental physical error limit $\mathcal{E}^*$ of simultaneous quantum measurement. The objective function explicitly minimizes the weighted trace of the approximation error matrix $Q$ \cite{chen2024}. While the constraints bound the decision variables within the physically valid POVM space, the definition of $Q_{jk}$ involves non-convex products. In the following subsection, this non-convex physical formulation will be equivalently transformed into a structured matrix optimization problem.

\subsection{Polynomial Matrix Programming Formulation}
\label{subsec:pmp_formulation}

While Problem~\ref{prob:sim_measurement} precisely captures the physical constraints and theoretical limit of simultaneous measurement, solving it directly is computationally intractable. The primary obstacle arises from the non-convex polynomial coupling between the POVM operators $\{M_i\}$ and the coefficients $f_j(i)$. To bridge the gap between physical measurement constraints and numerical optimization algorithms, we construct a high-dimensional matrix factorization framework that compacts the physical variables into block-structured matrices. We state the rigorous equivalence in the following theorem.

\begin{theorem}[Polynomial Matrix Programming Equivalence]
\label{thm:pmp_equiv}
\normalfont
The cost \eqref{eq:approx-error} can be written as:
\begin{equation}
\mathcal{E}=\mathrm{Tr}\left( (W \otimes \rho) \left(\mathbb{J}\mathbb{X} - F\right)^\dagger \tilde{M} \left(\mathbb{J}\mathbb{X} - F\right) \right). \label{eq:pmp_obj_trace}
\end{equation}
Then Problem~\ref{prob:sim_measurement} is mathematically equivalent to the following non-convex PMP problem formulated over a block-diagonal POVM matrix $\tilde{M} \in \mathbb{C}^{md \times md}$ and a decoding coefficients matrix $F \in \mathbb{R}^{md \times nd}$ \cite{chen2024, horn2013}:
\begin{subequations}
\label{eq:pmp_formulation}
\begin{align}
    & \min_{\tilde{M}, F} \mathcal{E}\label{eq:pmp_obj} \\
    \mathrm{s.t.} \quad & \tilde{M} = \mathrm{blkdiag}(M_1, M_2, \dots, M_m) \ge 0, \label{eq:pmp_m} \\
    & \mathbb{J}^T \tilde{M} \mathbb{J} = I_d, \label{eq:pmp_j} \\
    & F = f \otimes I_d, \label{eq:pmp_f}
\end{align}
\end{subequations}
where $m = d^2$ denotes the total number of measurement outcomes. According to standard Kraus representation \cite{nurdin2017book, paris2009}, a generalized POVM on a $d$-dimensional quantum system can be realized using at most $d^2$ elements without loss of generality. $\mathbb{X} = [X_1, X_2, \dots, X_n] \in \mathbb{C}^{d \times nd}$, $\mathbb{J} = \mathbf{1}_m \otimes I_d \in \mathbb{R}^{md \times d}$ with $\mathbf{1}_m = [1, \dots, 1]^T \in \mathbb{R}^m$, and $f = (f_j(i)) \in \mathbb{R}^{m \times n}$ contains all decoding coefficients.
\end{theorem}

\noindent\textbf{Proof of Theorem~\ref{thm:pmp_equiv}.} 
Define the error operator matrix $\mathbb{E} = \mathbb{J}\mathbb{X} - F \in \mathbb{C}^{md \times nd}$. The $(i,j)$-th $d \times d$ sub-block of $\mathbb{E}$ evaluates to $\mathbb{E}_{ij} = X_j - f_j(i)I_d$. By performing block matrix multiplication \cite{horn2013}, the $(j,k)$-th sub-block of the core quadratic matrix $Q_{\text{core}} = (\mathbb{J}\mathbb{X} - F)^\dagger \tilde{M} (\mathbb{J}\mathbb{X} - F) \in \mathbb{C}^{nd \times nd}$ expands to:
\begin{equation}
    (Q_{\text{core}})_{jk} = \sum_{i=1}^m \mathbb{E}_{ij}^\dagger M_i \mathbb{E}_{ik} = \sum_{i=1}^m \left( X_j - f_j(i)I_d \right)^\dagger M_i \left( X_k - f_k(i)I_d \right).
\end{equation}
Since the observables are Hermitian ($X_j = X_j^\dagger$) and $f_j(i) \in \mathbb{R}$, expanding the summation yields:
\begin{eqnarray}
    (Q_{\text{core}})_{jk} = && X_j \left(\sum_{i=1}^m M_i\right) X_k - X_j \left(\sum_{i=1}^m f_k(i)M_i\right) - \left(\sum_{i=1}^m f_j(i)M_i\right) X_k\notag\\
    && + \sum_{i=1}^m f_j(i) M_i f_k(i).
\end{eqnarray}
Substituting the POVM completeness relation $\sum_{i=1}^m M_i = I_d$ and the constructed system estimators $R_j = \sum_{i=1}^m f_j(i) M_i$, this sub-block simplifies precisely to:
\begin{equation}
    (Q_{\text{core}})_{jk} = \sum_{i=1}^m f_j(i) M_i f_k(i) - R_j X_k - X_j R_k + X_j X_k.
\end{equation}
Taking the trace with the quantum state $\rho$, $\mathrm{Tr}(\rho (Q_{\text{core}})_{jk})$ matches the exact error matrix element $Q_{jk}$ defined in Eq.~(9) of Ref.~\cite{chen2024}. For a general positive semidefinite weight matrix $W \in \mathbb{R}^{n \times n}$, the $(j,k)$-th sub-block of $(W \otimes \rho)$ is exactly $W_{jk}\rho$. Consequently, evaluating the global trace of the block matrix product yields $\mathrm{Tr}\left((W \otimes \rho) Q_{\text{core}}\right) = \sum_{j=1}^n \sum_{k=1}^n \mathrm{Tr}\left(W_{jk} \rho (Q_{\text{core}})_{kj}\right) = \sum_{j=1}^n \sum_{k=1}^n W_{jk} Q_{kj} = \mathrm{Tr}(WQ) = \mathcal{E}$. Thus, Problem~\ref{prob:sim_measurement} is strictly equivalent to the PMP formulation. 

Furthermore, expanding the objective function directly yields the matrix structure corresponding to Eq.~\eqref{eq:pmp_obj}:
\begin{equation}
    \mathcal{E} = \mathrm{Tr}\left( (W \otimes \rho) \left( F^T \tilde{M} F - F^T \tilde{M} \mathbb{J} \mathbb{X} - \mathbb{X}^\dagger \mathbb{J}^T \tilde{M} F + \mathbb{X}^\dagger \mathbb{X} \right) \right),\label{eq:error-optimisation-1}
\end{equation}
for which one considers the constrained optimization problem
$$
\min_{\tilde{M}, F} \mathcal{E}
$$
subject to $\tilde{M} = \mathrm{blkdiag}(M_1, \dots, M_m) \geq 0$, $\mathbb{J}^T \tilde{M} \mathbb{J} = I_d$, and $F = f \otimes I_d$. It is worth emphasizing why the optimization problem in Eq.~\eqref{eq:pmp_formulation} is fundamentally non-convex despite the fact that the constraint sets for $\tilde{M}$ in Eqs.~\eqref{eq:pmp_m}--\eqref{eq:pmp_j} and for $F$ in Eq.~\eqref{eq:pmp_f} are individually convex (linear and positive semidefinite). The non-convexity originates from the polynomial coupling between the decision variables $\tilde{M}$ and $F$ in the expanded objective function \eqref{eq:error-optimisation-1}, which contains a cubic (trilinear) matrix product $F^T \tilde{M} F$ and bilinear cross-terms $F^T \tilde{M} \mathbb{J}\mathbb{X}$. Although $\mathcal{E}$ is convex with respect to $\tilde{M}$ when $F$ is fixed, and convex (quadratic) with respect to $F$ when $\tilde{M}$ is fixed, it is not jointly convex with respect to $(\tilde{M}, F)$. Conversely, when one linearizes the objective function by introducing auxiliary matrix variables $Z_1 = F^T \tilde{M} F$ and $Z_2 = F^T \tilde{M}$ as in Eq.~\eqref{eq:error-optimisation-2} below, this polynomial non-convexity is directly transferred into the non-convex bilinear equality constraints defining the feasible set.
Furthermore, since the POVM matrix is constrained to be positive semidefinite ($\tilde{M} \ge 0$), the matrix $Q_{\text{core}} = (\mathbb{J}\mathbb{X} - F)^\dagger \tilde{M} (\mathbb{J}\mathbb{X} - F)$ is inherently positive semidefinite ($Q_{\text{core}} \ge 0$). Following the formulation in Ref.~\cite{chen2024}, the matrices $Z_1 = F^T \tilde{M} F \in \mathbb{C}^{nd \times nd}$ and $R = Z_2 \mathbb{J} = F^T \tilde{M} \mathbb{J} \in \mathbb{C}^{nd \times d}$ satisfy the positive semidefinite (PSD) inequality:
\begin{subequations}
\label{eq:psd_boundary_original}
\begin{gather}
    \begin{bmatrix} I_d & R^\dagger \\ R & Z_1 \end{bmatrix} = \begin{bmatrix} I_d & (Z_2 \mathbb{J})^\dagger \\ Z_2 \mathbb{J} & Z_1 \end{bmatrix} \ge 0, \\
    \mathrm{s.t.} \quad (Z_1)_{jk} = (Z_1)_{kj} = (Z_1)_{jk}^\dagger, \quad \forall j,k \\
    R_j = R_j^\dagger, \quad \forall j. 
\end{gather}
\end{subequations}
In terms of the variables $Z_1$, $Z_2$ the cost function $\mathcal{E}$ can be expressed as:
\begin{equation}
\mathcal{E} = {\rm Tr}\left((W \otimes \rho)\left(Z_1 - Z_2 \mathbb{J} \mathbb{X}^\dagger - \mathbb{X} \mathbb{J}^T Z_2^\dagger + \mathbb{X} \mathbb{X}^\dagger\right)\right) \label{eq:error-optimisation-2}
\end{equation}
The PSD boundary constraint Eq.\eqref{eq:psd_boundary_original} ensures that $Z_1 \ge R R^\dagger$, thereby guaranteeing the weighted mean-squared error is non-negative, $\mathcal{E} = \mathrm{Tr}(WQ) \ge 0$. The minimization of Eq.\eqref{eq:error-optimisation-2} with respect to the constraint Eq.\eqref{eq:psd_boundary_original} was studied by \cite{chen2024} as a convex relaxation of the optimizing $\mathcal{E}$ subject to the constraint \eqref{eq:problem1_formulation}; see \cite[Eq. (12)]{chen2024}. For the rest of this paper, we will denote the minimum value of this optimization problem as $\mathcal{E}_{SDP,1}$.

\subsection{Matrix Lifting Formulation and Rank-Constrained Optimization Problem Model}
\label{subsec:rcop_formulation}

To transform this non-linear polynomial problem into a structured mathematical form, we introduce the matrix lifting technique \cite{sun2017, sun2018}. We explicitly separate the complex polynomial variables---including the block-diagonal matrix $\tilde{M}$, the quadratic factorization term $Z_1 = F^T \tilde{M} F \in \mathbb{C}^{nd \times nd}$, and the bilinear term $Z_2 = F^T \tilde{M} \in \mathbb{C}^{nd \times md}$---into their real and imaginary parts, placing them as independent sub-blocks into two real symmetric positive semidefinite lifted matrices $W_1$ and $W_2$ \cite{horn2013, nurdin2017book}.

According to the algorithmic implementation, we configure the block row/column index axes inside the two lifted matrices and define their respective dimensions as follows:
\begin{itemize}
    \item \textbf{Matrix $W_1$ (Dimension: $3nd \times 3nd$):} We configure three block axes $r_1, r_2, r_3$, where the row and column dimension of each sub-axis is strictly $nd$.
    \item \textbf{Matrix $W_2$ (Dimension: $(3md + 3nd) \times (3md + 3nd)$):} We configure six block axes $g_1, g_2, g_3, g_4, g_5, g_6$. Among them, the internal block dimension for index axes $g_1, g_2, g_5$ is configured as $md$, whereas the internal block dimension for index axes $g_3, g_4, g_6$ is configured as $nd$.
\end{itemize}

Based on the structural definitions above, we construct the low-rank block-column factor matrices $\Theta_1 \in \mathbb{R}^{3nd \times nd}$ and $\Theta_2 \in \mathbb{R}^{(3md+3nd) \times md}$, and expand them into two real symmetric positive semidefinite matrices $W_1 \ge 0$ and $W_2 \ge 0$ via outer products:
\begin{equation}
    \Theta_1 = \begin{bmatrix} I_{nd} \\ {\rm Re}(Z_1) \\ {\rm Im}(Z_1) \end{bmatrix}, \quad \Theta_2 = \begin{bmatrix} I_{md} \\ {\rm Re}(\tilde{M}) \\ {\rm Re}(Z_2) \\ F^T \\ {\rm Im}(\tilde{M}) \\ {\rm Im}(Z_2) \end{bmatrix},
    \label{eq:theta_factors}
\end{equation}
\begin{equation}
    W_1 = \Theta_1 \Theta_1^T \ge 0, \quad W_2 = \Theta_2 \Theta_2^T \ge 0.
    \label{eq:outer_product}
\end{equation}

To ensure that the sub-blocks within the lifted matrices strictly reproduce the physical meanings and mathematical interconnections of the original operators through linear matrix equalities (LMEs) and linear matrix inequalities (LMIs), we impose the following full set of structural constraints:
\begin{itemize}
    \item \textbf{Definitions and Constraints of POVM and Decoding Coefficients Matrix:}
    To ensure that sub-blocks $W_2(g_2, g_1)$ ($\mathrm{Re}(\tilde{M})$), $W_2(g_5, g_1)$ ($\mathrm{Im}(\tilde{M})$), and $W_2(g_1, g_4)$ ($F$) strictly fulfill the physical definitions and structural requirements of $\tilde{M}$ and $F$ in Eqs.~\eqref{eq:pmp_m}--\eqref{eq:pmp_f}, we impose:
    \begin{equation}
    \begin{gathered}
        W_2(g_2, g_1) + \mathrm{i} W_2(g_5, g_1) = \mathrm{blkdiag}(M_1, M_2, \dots, M_m) \ge 0,\\
        \mathbb{J}^T W_2(g_2, g_1) \mathbb{J} = I_d, \quad \mathbb{J}^T W_2(g_5, g_1) \mathbb{J} = 0,
    \end{gathered}
    \label{eq:povm_constraints}
    \end{equation}
    \begin{equation}
         W_2(g_1, g_4) = f \otimes I_d,\quad  f = (f_j(i)) \in \mathbb{R}^{m \times n},
         \label{eq:decoding_structure}
    \end{equation}
    which strictly preserve the block-diagonality, positive semidefiniteness, and completeness of the POVM matrix $\tilde{M}$, as well as the Kronecker structure of the decoding matrix $F$.
    \item \textbf{Block Hermitian Symmetry:}
    \begin{subequations}
    \label{eq:hermitian_sym}
    \begin{align}
        W_1(r_2, r_1) &= W_1(r_2, r_1)^T, \quad W_1(r_3, r_1) = -W_1(r_3, r_1)^T, \\
        W_2(g_2, g_1) &= W_2(g_2, g_1)^T, \quad W_2(g_5, g_1) = -W_2(g_5, g_1)^T.
    \end{align}
    \end{subequations}
    \item \textbf{Linear Constraints of Block Matrices:}
    \begin{subequations}
    \label{eq:linear_constraints}
    \begin{align}  
        W_1(r_2, r_1) &= W_2(g_3, g_4), \quad W_1(r_3, r_1) = W_2(g_6, g_4), \\
        W_2(g_3, g_1) &= W_2(g_4, g_2), \quad W_2(g_6, g_1) = -W_2(g_4, g_5).
    \end{align}
    \end{subequations}
    \item \textbf{Basis Identity Matrices:}
    \begin{equation}
        W_1(r_1, r_1) = I_{nd}, \quad W_2(g_1, g_1) = I_{md}.
        \label{eq:basis_identity}
    \end{equation}
    \item \textbf{Positive Semidefinite Boundary Constraint:}
    In the multiparameter estimation framework of Eq.~(12) in Ref.~\cite{chen2024}, the precision boundary is restricted by the PSD inequality in Eq.~\eqref{eq:psd_boundary_original}, where the matrix variables are $Z_1$ and $R = Z_2 \mathbb{J} \in \mathbb{C}^{nd \times d}$. For our real symmetric lifted matrices, this boundary is equivalently transformed from Eq.~\eqref{eq:psd_boundary_original} into the following real symmetric LMI constraint:
    \begin{equation}
        \begin{bmatrix}
        I_d & (W_2(g_3, g_1) \mathbb{J})^T & 0_d & (W_2(g_6, g_1) \mathbb{J})^T \\
        W_2(g_3, g_1) \mathbb{J} & W_1(r_2, r_1) & -W_2(g_6, g_1) \mathbb{J} & -W_1(r_3, r_1) \\
        0_d & -(W_2(g_6, g_1) \mathbb{J})^T & I_d & (W_2(g_3, g_1) \mathbb{J})^T \\
        W_2(g_6, g_1) \mathbb{J} & W_1(r_3, r_1) & W_2(g_3, g_1) \mathbb{J} & W_1(r_2, r_1)
        \end{bmatrix} \ge 0.
        \label{eq:psd_boundary}
    \end{equation}
    Strict operator Hermitian symmetry and sub-block exchange symmetry constraints are applied to the sub-blocks \cite{chen2024}:
    \begin{enumerate}
        \item For the internal sub-block $Z_1$ of the matrix $W_1$:
         \begin{subequations}
         \label{eq:z1_subblock_sym}
         \begin{align}
            W_1(r_2, r_1)_{jk} &= W_1(r_2, r_1)_{kj}, \quad W_1(r_2, r_1)_{jk} = \left(W_1(r_2, r_1)_{jk}\right)^T, \notag \\
            &\quad \forall j,k \in \{1,\dots,n\}, \\
            W_1(r_3, r_1)_{jk} &= W_1(r_3, r_1)_{kj}, \quad W_1(r_3, r_1)_{jk} = -\left(W_1(r_3, r_1)_{jk}\right)^T, \notag \\
            &\quad \forall j,k \in \{1,\dots,n\}.
         \end{align}
         \end{subequations}
        \item For the estimator mapping matrix $R$, each independent sub-block component must strictly preserve its self-adjoint Hermitian property \cite{chen2024}:
        \begin{align}
            (W_2(g_3, g_1) \mathbb{J})_j &= (W_2(g_3, g_1) \mathbb{J})_j^T, \quad  (W_2(g_6, g_1) \mathbb{J})_j = -(W_2(g_6, g_1) \mathbb{J})_j^T, \notag \\
            & \quad \forall j \in \{1,\dots,n\},
            \label{eq:mapping_hermitian}
        \end{align}
        which is implemented by setting its real component block symmetric and its imaginary component block anti-symmetric.
    \end{enumerate}
\end{itemize}

In addition, the lifted matrices $W_1$ and $W_2$ yield a physically implementable POVM measurement scheme if and only if they lie on the low-rank manifold governed by the exact rank constraints \cite{sun2017, sun2018}:
\begin{equation}
    \text{Rank}(W_1) \le nd, \quad \text{Rank}(W_2) \le md.
    \label{eq:rank_constraints}
\end{equation}

We now state the rigorous equivalence between the PMP problem and the RCOP model in the following theorem.

\begin{theorem}[Rank-Constrained LME and LMI Equivalence]
\label{thm:rcop_equiv}
\normalfont
The non-convex polynomial matrix programming (PMP) problem in Eq.~\eqref{eq:pmp_formulation} of Section~\ref{subsec:pmp_formulation} is mathematically equivalent to the following rank-constrained optimization problem (RCOP) formulated over the real symmetric lifted matrices $W_1 \in \mathbb{R}^{3nd \times 3nd}$ and $W_2 \in \mathbb{R}^{(3md+3nd) \times (3md+3nd)}$ \cite{nurdin2009, nurdin2017book}:
\begin{align}
    \min_{W_1, W_2} \mathcal{E} = {\rm Tr}\left((W \otimes \rho)\left(Z_1 - Z_2 \mathbb{J} \mathbb{X}^\dagger - \mathbb{X} \mathbb{J}^T Z_2^\dagger + \mathbb{X} \mathbb{X}^\dagger\right)\right),
    \label{eq:rcop_obj}
\end{align}
where $Z_1 = W_1(r_2, r_1) + \mathrm{i} W_1(r_3, r_1)$ and $Z_2 = W_2(g_3, g_1) + \mathrm{i} W_2(g_6, g_1)$, subject to:
\begin{enumerate}
    \item[1.] Positive Semidefiniteness: $W_1 \ge 0, \quad W_2 \ge 0$ (Eq.~\eqref{eq:outer_product});
    \item[2.] Rank Constraints: $\text{Rank}(W_1) \le nd, \quad \text{Rank}(W_2) \le md$ (Eq.~\eqref{eq:rank_constraints});
    \item[3.] Definitions and Constraints of POVM and Decoding Coefficients Matrix  (Eqs.~\eqref{eq:povm_constraints} and \eqref{eq:decoding_structure});
    \item[4.] Block Hermitian Symmetry (Eq.~\eqref{eq:hermitian_sym});
    \item[5.] Linear Constraints of Block Matrices (Eq.~\eqref{eq:linear_constraints});
    \item[6.] Basis Identity Matrices (Eq.~\eqref{eq:basis_identity});
    \item[7.] Positive Semidefinite Boundary and Sub-Block Symmetries (Eqs.~\eqref{eq:psd_boundary}--\eqref{eq:mapping_hermitian}).
\end{enumerate}
\end{theorem}

\noindent\textbf{Proof of Theorem~\ref{thm:rcop_equiv}.} 
\begin{itemize}
    \item \textbf{Necessity:} Inspired by the rank-constrained LMI formulation used to resolve non-convex physical realizability conditions in quantum LQG control \cite{nurdin2009, nurdin2017book}, let $(\tilde{M}, F)$ be a feasible solution to the PMP problem \eqref{eq:pmp_formulation}. We construct the real block-column factor matrices $\Theta_1 \in \mathbb{R}^{3nd \times nd}$ and $\Theta_2 \in \mathbb{R}^{(3md+3nd) \times md}$ as in Eq.~\eqref{eq:theta_factors} with identity top blocks satisfying Eq.~\eqref{eq:basis_identity}. By generating the lifted matrices via outer products $W_1 = \Theta_1 \Theta_1^T \ge 0$ and $W_2 = \Theta_2 \Theta_2^T \ge 0$ in Eq.~\eqref{eq:outer_product}, it directly follows that $\mathrm{Rank}(W_1) \le \mathrm{col}(\Theta_1) = nd$ and $\mathrm{Rank}(W_2) \le \mathrm{col}(\Theta_2) = md$ \cite{horn2013}, fulfilling Eq.~\eqref{eq:rank_constraints}. Since $(\tilde{M}, F)$ is a physically valid solution to PMP, $\tilde{M}$ satisfies the POVM block-diagonality, positivity, and completeness in Eq.~\eqref{eq:povm_constraints}, while $F$ preserves the Kronecker structure in Eq.~\eqref{eq:decoding_structure}. Following the matrix lifting scheme for linear quantum systems \cite{nurdin2017book}, the non-convex bilinear relations $Z_1 = Z_2 F$ and $Z_2 = F^T \tilde{M}$ are exactly encoded into the off-diagonal blocks of $\Theta_1 \Theta_1^T$ and $\Theta_2 \Theta_2^T$, which yield the linear block matrix equalities in Eq.~\eqref{eq:linear_constraints}. Furthermore, the outer products naturally satisfy the block Hermitian symmetries in Eq.~\eqref{eq:hermitian_sym} and directly map to the real symmetric PSD boundary constraints in Eqs.~\eqref{eq:psd_boundary}--\eqref{eq:mapping_hermitian}.
    \item \textbf{Sufficiency:} Conversely, let $(W_1, W_2)$ be a feasible solution to the RCOP satisfying $W_1 \ge 0$ and $W_2 \ge 0$ (Eq.~\eqref{eq:outer_product}), along with the rank constraints $\mathrm{Rank}(W_1) \le nd$ and $\mathrm{Rank}(W_2) \le md$ (Eq.~\eqref{eq:rank_constraints}). By the Burer-Monteiro low-rank factorization theorem \cite{burer2003}, there exist factor matrices $\Theta_1$ and $\Theta_2$ such that $W_1 = \Theta_1 \Theta_1^T$ and $W_2 = \Theta_2 \Theta_2^T$. Since the top-left basis blocks of $W_1$ and $W_2$ are constrained to identity matrices via Eq.~\eqref{eq:basis_identity}, their ranks are at least $nd$ and $md$, implying $\mathrm{Rank}(W_1) = nd$ and $\mathrm{Rank}(W_2) = md$. An orthogonal gauge transformation then uniquely aligns the top blocks of $\Theta_1$ and $\Theta_2$ to $I_{nd}$ and $I_{md}$ as in Eq.~\eqref{eq:theta_factors}. As demonstrated in rank-constrained LMI solutions \cite{nurdin2017book}, this identity-anchored outer-product structure forces all off-diagonal $(i,j)$ sub-blocks of $W_1$ and $W_2$ to equal the exact product of their $(i,1)$ and $(1,j)$ basis blocks. Specifically, the linear block mappings in Eq.~\eqref{eq:linear_constraints} enforce $\mathrm{Re}(Z_2) = F^T \mathrm{Re}(\tilde{M})$, $\mathrm{Im}(Z_2) = F^T \mathrm{Im}(\tilde{M})$, and $Z_1 = Z_2 F = F^T \tilde{M} F$, enabling lossless extraction of the physical variables $\tilde{M} = W_2(g_2, g_1) + \mathrm{i} W_2(g_5, g_1)$ and $F = W_2(g_1, g_4)$. Combined with Eqs.~\eqref{eq:povm_constraints}--\eqref{eq:hermitian_sym} and \eqref{eq:psd_boundary}--\eqref{eq:mapping_hermitian}, the extracted $(\tilde{M}, F)$ is guaranteed to be a physically valid POVM and decoder achieving the exact error $\mathcal{E}$.
\end{itemize}

\vspace{0.5em}
\noindent\textbf{Physical Necessity of Structural and Rank Constraints:} 
It is instructive to examine what goes wrong if any of the constraints in Eqs.~\eqref{eq:povm_constraints}--\eqref{eq:rank_constraints} are omitted. First, if the structural LMEs/LMIs in Eqs.~\eqref{eq:povm_constraints}--\eqref{eq:mapping_hermitian} are removed, the sub-blocks cease to represent valid quantum measurement operators: omitting Eq.~\eqref{eq:povm_constraints} violates POVM positivity ($M_i \ge 0$) or completeness ($\sum_{i=1}^m M_i = I_d$), leading to negative or unnormalized outcome probabilities $p_i = \mathrm{Tr}(\rho M_i)$; omitting Eq.~\eqref{eq:decoding_structure} breaks the Kronecker structure $F = f \otimes I_d$, meaning the post-processing operation cannot be realized by classical scalar weighting $f_j(i)$ of the measurement outcomes. Second, if Eqs.~\eqref{eq:povm_constraints}--\eqref{eq:mapping_hermitian} are kept but the rank constraints in Eq.~\eqref{eq:rank_constraints} are dropped (which corresponds to a pure SDP relaxation), the required nonlinear factorizations $Z_1 = F^T \tilde{M} F$ and $Z_2 = F^T \tilde{M}$ are no longer guaranteed. In other words, the pure SDP scheme does not fully conform to the mathematical definition required to construct a valid POVM and decoder, which leads to a relaxed bound $\mathcal{E}_{\text{SDP,2}}$ that is in general not physically achievable (as demonstrated in Case 2 of Section 4). By contrast, enforcing the rank constraints in our scheme ensures that the constructed POVM and decoder always strictly satisfy their definitions.

\section{Algorithmic Framework}
This section elaborates on the six-stage computational architecture developed to solve the non-convex RCOP formulated in Section~\ref{subsec:rcop_formulation}. From an optimization perspective, let $\mathcal{E}^*$ denote the true (unknown) global minimum physically realizable measurement error of Problem~\ref{prob:sim_measurement}. Removing the rank constraints yields a convex SDP relaxation whose minimum $\mathcal{E}_{\text{SDP,2}}$ provides a mathematical bound ($\mathcal{E}_{\text{SDP,2}} \le \mathcal{E}^*$). Conversely, any solution $(W_1, W_2)$ that strictly satisfies all structural LMEs/LMIs and the rank constraints in Eq.~\eqref{eq:rank_constraints} corresponds to a valid physical POVM and decoder $(\tilde{M}, F)$, thus providing a certified achievable bound on $\mathcal{E}^*$. Our algorithmic strategy first establishes the convex relaxation bound $\mathcal{E}_{\text{SDP,2}}$ (Phase 1) as lower bound, then employs residual-buffered alternating optimization to construct a high-quality, rank-feasible starting point with certified upper bound $\mathcal{E}_{\text{seed}}$ (Phases 2--4), and finally executes an outer bisection search coupled with inner iterative rank minimization (IRM) \cite{sun2017, sun2018} to push the achievable bound $\mathcal{E}_{\text{IRM with Bisection}}$ down toward $\mathcal{E}_{\text{SDP,2}}$ (Phases 5--6), confining the true physical limit within the sandwiched inequality:
\begin{equation}
    \mathcal{E}_{\text{SDP,2}} \le \mathcal{E}^* \le \mathcal{E}_{\text{IRM with Bisection}} \le \mathcal{E}_{\text{seed}}.
    \label{eq:sandwich_bounds}
\end{equation}

\subsection{Phase 1: Pure SDP Bound and Operator Extraction}
The algorithm initiates by removing Constraint 2 (the rank constraints on $W_1$ and $W_2$) of the RCOP in Theorem~\ref{thm:rcop_equiv}. Upon removing this non-convex manifold restriction, the RCOP degenerates into a convex SDP problem. By solving this convex relaxation, we obtain a mathematical error bound under the given parameters, denoted as $\mathcal{E}_{\text{SDP,2}}$. However, because the rank constraints are bypassed, the resulting high-rank matrix solutions typically reside in a non-physical space, and this bound may not be achievable by any valid POVM scheme.

To steer the variables toward the low-rank manifold, the algorithm utilizes a trace minimization scheme (nuclear norm relaxation) \cite{fazel2003, recht2010}. Once $\mathcal{E}_{\text{SDP,2}}$ is established, we moderately relax this boundary to obtain new matrices $W_1$ and $W_2$ with a lower rank structure. For $\mathcal{E}_{\text{SDP,2}} > 0$, we introduce a relaxation coefficient $\lambda > 1$ to relax the boundary to:
\begin{equation}
    \mathcal{E} \le \lambda \cdot \mathcal{E}_{\text{SDP,2}}. \label{eq:relax_lambda}
\end{equation}
For $\mathcal{E}_{\text{SDP,2}} \approx 0$, since a near-zero bound invalidates proportional scaling, we implement a real positive constant $c > 0$ as the relaxation limit:
\begin{equation}
    \mathcal{E} \le c. \label{eq:relax_constant}
\end{equation}
With the relaxed boundary acting as a constraint alongside all other structural constraints (except Constraint 2), we minimize the trace of the lifted matrices:
\begin{equation}
    \min_{W_1, W_2} \left( \mathrm{Tr}(W_1) + \mathrm{Tr}(W_2) \right). \label{eq:trace_min}
\end{equation}
This trace minimization squeezes non-essential eigenvalues toward zero, inducing a low-rank-favoring structure \cite{recht2010}. The operators $F$, $\tilde{M}$, $Z_1$, and $Z_2$ extracted from the resulting $W_1$ and $W_2$ inherit this structure, providing a favorable initial structure for the subsequent joint optimization.

\subsection{Phase 2: Operator Joint Optimization with Residual Absorption}
To circumvent numerical deadlock caused by rigid non-convex bilinear equality constraints in high-dimensional spaces, this stage temporarily suspends optimization over the lifted matrices $W_1$ and $W_2$. Instead, it operates directly on the lower-dimensional physical variable space $(\tilde{M}, F, Z_1, Z_2)$ extracted from Phase 1.

Physically, a valid measurement scheme must satisfy the exact factorizations $Z_1 = F^T \tilde{M} F$ and $Z_2 = F^T \tilde{M}$ \cite{chen2024}. However, enforcing these rigid non-convex equalities directly from an unfactored SDP solution causes alternating coordinate descent iterations to stall. To resolve this, we introduce a complex-valued residual absorption matrix $\Delta \in \mathbb{C}^{nd \times md}$, transforming the rigid equalities into buffered relations $Z_1 = (Z_2 + \Delta)F$ and $(Z_2 + \Delta) = F^T \tilde{M}$. The matrix $\Delta$ provides an additional degree of freedom during alternating iterations while being strictly constrained to satisfy $\mathbb{J}$: $\Delta \mathbb{J} = 0$. This constraint guarantees that the physical estimator operator $R = Z_2 \mathbb{J}$ is invariant under $\Delta$: $(Z_2 + \Delta)\mathbb{J} = Z_2 \mathbb{J} = R$. Consequently, $\Delta$ has zero impact on the physical cost $\mathcal{E}$, acting purely as a numerical buffer that absorbs structural misalignments and factorization discrepancies and establishes a high-quality starting point for the subsequent rank reduction \cite{nurdin2017book, sun2017}.

In the joint optimization loop, the algorithm executes a three-step alternating coordinate descent strategy where two variables are fixed and the remaining one is optimized:
\begin{itemize}
    \item \textbf{Step 2.1 (Optimize and Update $\Delta$):} Fixing the current $F$ and $\tilde{M}$, solve a convex quadratic programming (QP) subproblem with respect to $\Delta$, subject to $\Delta \mathbb{J} = 0$:
    \begin{equation}
        \min_{\Delta} \|Z_1 - (Z_2 + \Delta)F\|^2 + \|(Z_2 + \Delta) - F^T \tilde{M}\|^2
        \label{eq:step2_1}
    \end{equation}

    \item \textbf{Step 2.2 (Optimize and Update $F$):} Fixing the latest $\Delta$ and $\tilde{M}$, update the decoding coefficient matrix $f \in \mathbb{R}^{m \times n}$ by solving the unconstrained convex QP subproblem, reconstructing $F = f \otimes I_d$:
    \begin{equation}
        \min_{f} \|Z_1 - (Z_2 + \Delta)F(f)\|^2 + \|(Z_2 + \Delta) - F(f)^T \tilde{M}\|^2.
        \label{eq:step2_2}
    \end{equation}

    \item \textbf{Step 2.3 (Optimize and Update $\tilde{M}$):} Fixing the latest $\Delta$ and $F$, refine all diagonal sub-blocks $M_i$ of the POVM operator $\tilde{M}$ by solving the convex QP subproblem subject to POVM positivity ($M_i \ge 0$) and completeness ($\sum_{i=1}^m M_i = I_d$):
    \begin{equation}
        \min_{\{M_i\}} \|(Z_2 + \Delta) - F^T \tilde{M}(M_i)\|^2.
        \label{eq:step2_3}
    \end{equation}
\end{itemize}
Upon completion of Step 2.3, the algorithm proceeds to the next round of alternating joint optimization iterations until a preset iteration number is reached. The resulting operators are denoted as $\Delta_{\text{opt}}$, $F_{\text{opt}}$, and $\tilde{M}_{\text{opt}}$.

\subsection{Phase 3: Residual Extraction and Starting-Point Validation}
This stage quantitatively evaluates how closely the operators $F_{\text{opt}}$, $\tilde{M}_{\text{opt}}$, and $\Delta_{\text{opt}}$ obtained from Phase~2 approximately satisfy the polynomial matrix constraints, which directly determines the quality of the starting point for subsequent rank reduction.

Specifically, the algorithm evaluates three factorization residuals:
\begin{subequations}
\label{eq:phase3_residuals}
   \begin{align}
    r_{1} &= \left\| Z_{1} - F_{\text{opt}}^T \tilde{M}_{\text{opt}} F_{\text{opt}} \right\|, \\
    r_{2} &= \left\| Z_{1} - (Z_{2} + \Delta_{\text{opt}}) F_{\text{opt}} \right\|, \\
    r_{3} &= \left\| (Z_{2} + \Delta_{\text{opt}}) - F_{\text{opt}}^T \tilde{M}_{\text{opt}} \right\|.
    \end{align}
\end{subequations}
Here, $Z_1$ and $Z_2$ are the matrices extracted from the relaxed SDP in Phase~1. The residual $r_1$ measures the discrepancy in the polynomial matrix constraint $Z_1 = F_{\text{opt}}^T \tilde{M}_{\text{opt}} F_{\text{opt}}$, while $r_2$ and $r_3$ measure the discrepancies in the buffered factorizations $Z_1 = (Z_2 + \Delta_{\text{opt}})F_{\text{opt}}$ and $Z_2 + \Delta_{\text{opt}} = F_{\text{opt}}^T \tilde{M}_{\text{opt}}$, respectively. The sole purpose of these checks is to verify that $F_{\text{opt}}$, $\tilde{M}_{\text{opt}}$, and $\Delta_{\text{opt}}$ approximately satisfy the polynomial matrix constraints closely enough to provide a good starting point for rank reduction. When $r_1$, $r_2$, and $r_3$ are all small (e.g., $< 10^{-2}$), the operators are accepted for constructing the seed matrices in Phase~4; otherwise, we adjust the relaxation parameter $\lambda$ or $c$ in Phase~1 and repeat the procedure.

\subsection{Phase 4: Matrices Reconstruction and Seed Evaluation}
In this stage, we use the aligned operators $F_{\text{opt}}$, $\tilde{M}_{\text{opt}}$, and $\Delta_{\text{opt}}$ to reconstruct exact low-rank ``seed matrices'' $W_{1,\text{seed}}$ and $W_{2,\text{seed}}$ as a feasible starting point for rank reduction.

First, we define the seed sub-blocks:
\begin{equation}
    Z_{2,\text{seed}} = F_{\text{opt}}^T \tilde{M}_{\text{opt}} - \Delta_{\text{opt}}, \quad Z_{1,\text{seed}} = (Z_{2,\text{seed}} + \Delta_{\text{opt}}) F_{\text{opt}}.
\end{equation}
Subsequently, these operators are embedded into the block-column bases $\Theta_{1,\text{seed}}$ and $\Theta_{2,\text{seed}}$. Owing to the inclusion of the real and imaginary parts of $\Delta_{\text{opt}}$, the block axes of $W_{2}$ are expanded from 6 to 8 (appending axes $g_7$ and $g_8$, each of dimension $nd$), expanding the total dimension of $W_{2}$ to $(3md + 5nd) \times (3md + 5nd)$:
\begin{equation}
    \Theta_{1,\text{seed}} = \begin{bmatrix} I_{nd} \\ {\rm Re}(Z_{1,\text{seed}}) \\ {\rm Im}(Z_{1,\text{seed}}) \end{bmatrix}, \quad \Theta_{2,\text{seed}} = \begin{bmatrix} I_{md} \\ {\rm Re}(\tilde{M}_{\text{opt}}) \\ {\rm Re}(Z_{2,\text{seed}}) \\ F_{\text{opt}}^T \\ {\rm Im}(\tilde{M}_{\text{opt}}) \\ {\rm Im}(Z_{2,\text{seed}}) \\ {\rm Re}(\Delta_{\text{opt}}) \\ {\rm Im}(\Delta_{\text{opt}}) \end{bmatrix}.
\end{equation}
Through outer products, we synthesize the seed matrices $W_{1,\text{seed}} = \Theta_{1,\text{seed}} \Theta_{1,\text{seed}}^T \ge 0$ and $W_{2,\text{seed}} = \Theta_{2,\text{seed}} \Theta_{2,\text{seed}}^T \ge 0$. Because the underlying block bases adopt an outer product structure, $W_{1,\text{seed}}$ and $W_{2,\text{seed}}$ automatically satisfy the rank constraints, with ranks strictly equal to $nd$ and $md$, respectively. Concurrently, we evaluate the seed approximation error:
\begin{equation}
    \mathcal{E}_{\text{seed}} = {\rm Tr}\left((W \otimes \rho)\left(Z_{1,\text{seed}} - Z_{2,\text{seed}} \mathbb{J} \mathbb{X}^\dagger - \mathbb{X} \mathbb{J}^T Z_{2,\text{seed}}^\dagger + \mathbb{X} \mathbb{X}^\dagger\right)\right).
\end{equation}
Because $(W_{1,\text{seed}}, W_{2,\text{seed}})$ is a fully valid rank-feasible solution, $\mathcal{E}_{\text{seed}}$ represents a certified achievable upper bound on the minimum physical error $\mathcal{E}^*$.

After setting $W_{1,\text{seed}}$ and $W_{2,\text{seed}}$ as the starting point for Phase 5, all structural constraints of the RCOP problem (except the rank Constraint 2) are reimposed on $W_1$ and $W_2$. Due to the incorporation of the residual absorption matrix $\Delta$ in blocks $g_7$ and $g_8$, the revised \textbf{Linear Constraints of Block Matrices} take the form:
\begin{align}
    W_1(r_2, r_1) &= W_2(g_3, g_4) + W_2(g_7, g_4), \\
    W_1(r_3, r_1) &= W_2(g_6, g_4) + W_2(g_8, g_4), \\
    W_2(g_3, g_1) &= W_2(g_4, g_2) - W_2(g_7, g_1), \\
    W_2(g_6, g_1) &= -W_2(g_4, g_5) - W_2(g_8, g_1).
\end{align}
Meanwhile, the null-space projection constraints on $\Delta$ are enforced via:
\begin{equation}
    W_2(g_7, g_1) \mathbb{J} = 0, \quad W_2(g_8, g_1) \mathbb{J} = 0.
\end{equation}

\subsection{Phase 5: Dual-Structure Algorithm: Inner IRM Projection and Outer Bisection Search}
This stage forms the rank-constrained optimization framework, coupling an outer bisection search over the error target with an inner IRM null-space projection loop \cite{sun2017, sun2018, fazel2003}.

The algorithm initializes the error exploration interval as $[\mathcal{E}_{\text{low}},\ \mathcal{E}_{\text{high}}] = [\mathcal{E}_{\text{SDP,2}}, \ \mathcal{E}_{\text{seed}}]$, where $\mathcal{E}_{\text{SDP,2}}$ is the convex relaxation bound and $\mathcal{E}_{\text{seed}}$ is the initial rank-feasible upper bound. In each outer bisection iteration, the midpoint $\mathcal{E}_{\text{mid}} = (\mathcal{E}_{\text{low}} + \mathcal{E}_{\text{high}})/2$ is selected and appended to the constraint set as a trial error ceiling:
\begin{equation}
    \mathcal{E} \le \mathcal{E}_{\text{mid}}.
\end{equation}

Once $\mathcal{E}_{\text{mid}}$ is fixed, the inner IRM loop executes iterative null-space projections to check whether a rank-feasible solution exists \cite{sun2017, sun2018}. At inner iteration $k$ (initialized with $W_1^{(0)} = W_{1,\text{seed}}$ and $W_2^{(0)} = W_{2,\text{seed}}$):
\begin{enumerate}
    \item \textbf{Eigenvalue Decomposition and Null-Space Extraction:} Compute the spectral decompositions $W_1^{(k)} = U_1 \Lambda_1 U_1^T$ and $W_2^{(k)} = U_2 \Lambda_2 U_2^T$, with eigenvalues sorted in ascending order: $\lambda_{1,1} \le \lambda_{1,2} \le \dots \le \lambda_{1,3nd}$ and $\lambda_{2,1} \le \lambda_{2,2} \le \dots \le \lambda_{2,3md+5nd}$. The eigenvectors corresponding to the smallest $(3nd - nd) = 2nd$ eigenvalues of $W_1^{(k)}$ and the smallest $(3md+5nd - md) = 2md+5nd$ eigenvalues of $W_2^{(k)}$ are extracted as columns:
    \begin{equation}
        U_{1,\text{null}}^{(k)} = \begin{bmatrix} u_{1,1}, u_{1,2}, \dots, u_{1,2nd} \end{bmatrix} \in \mathbb{R}^{3nd \times 2nd},
    \end{equation}
    \begin{equation}
        U_{2,\text{null}}^{(k)} = \begin{bmatrix} u_{2,1}, u_{2,2}, \dots, u_{2,2md+5nd} \end{bmatrix} \in \mathbb{R}^{(3md+5nd) \times (2md+5nd)}.
    \end{equation}

    \item \textbf{Null-Space Projection Optimization:} Construct the orthogonal projection matrices $P_{1,\text{null}}^{(k)} = U_{1,\text{null}}^{(k)} (U_{1,\text{null}}^{(k)})^T$ and $P_{2,\text{null}}^{(k)} = U_{2,\text{null}}^{(k)} (U_{2,\text{null}}^{(k)})^T$. Update $W_1^{(k+1)}$ and $W_2^{(k+1)}$ by solving:
    \begin{equation}
        \min_{W_1, W_2} \left( \mathrm{Tr}(P_{1,\text{null}}^{(k)} W_1) + \mathrm{Tr}(P_{2,\text{null}}^{(k)} W_2) \right)
        \label{eq:irm_projection_sdp}
    \end{equation}
    subject to $\mathcal{E} \le \mathcal{E}_{\text{mid}}$ and all constraints of the RCOP scheme, except for the rank constraints.
\end{enumerate}

\textbf{Inner Loop Stopping Criteria:} After each projection, the numerical ranks are evaluated with tolerance $\tau$ (e.g., $10^{-6}$). Rank reduction succeeds when
\begin{equation}
    \operatorname{rank}_{\tau}(W_1^{(k+1)}) \leq nd, \qquad
    \operatorname{rank}_{\tau}(W_2^{(k+1)}) \leq md.
\end{equation}
Otherwise, the inner loop continues up to its prescribed iteration limit $k_{\text{max}}$.

\textbf{Outer Loop Bisection Update:} If the inner IRM loop succeeds in recovering a rank-feasible solution at $\mathcal{E}_{\text{mid}}$, $\mathcal{E}_{\text{mid}}$ is certified as a new tighter achievable upper bound, so the outer loop updates $\mathcal{E}_{\text{high}} = \mathcal{E}_{\text{mid}}$ and saves the current matrices $(W_1, W_2)$ as the best feasible solution; otherwise, it raises the lower exploration floor ($\mathcal{E}_{\text{low}} = \mathcal{E}_{\text{mid}}$). The outer loop terminates when $|\mathcal{E}_{\text{high}} - \mathcal{E}_{\text{low}}|$ falls below our predefined threshold (e.g., $10^{-4}$), outputting the final certified achievable bound $\mathcal{E}_{\text{IRM with Bisection}} = \mathcal{E}_{\text{high}}$.

\subsection{Phase 6: Verification of All Constraints}
In the final stage, we retrieve the best rank-feasible solution matrices $(W_1, W_2)$ saved from Phase 5 and independently validate whether every single constraint from 1 to 7 of the RCOP problem defined in Section~2 is satisfied within acceptable error range (e.g., $< 10^{-7}$), thereby demonstrating the physical implementability of the proposed measurement scheme.

All convex SDP and QP subproblems across Phase 1 to Phase 6 are modeled using the YALMIP toolbox in MATLAB and solved via the primal-dual interior-point solver MOSEK.

\section{Numerical Results and Analysis}

This section evaluates the performance of the proposed algorithmic framework across tested quantum states drawn from Refs.~\cite{chen2024, chen2024supp, nurdin2024a}. These test cases cover a three-dimensional mixed state \cite{chen2024}, a four-dimensional mixed state \cite{chen2024supp}, a self-designed pure state whose exact tradeoff can be derived analytically \cite{chen2024supp}, and a QCRB-saturable parameterized mixed state \cite{nurdin2024a}. Moreover, for Case 1 and Case 3, we perform comparative analyses between two rank-reduction algorithms: the proposed dual-structure IRM with Bisection algorithm (outer bisection loop with inner penalty-free projection) \cite{fazel2003, sun2017} and the penalty-weighted pure IRM algorithm \cite{sun2017}.

\begin{remark}
\label{rem:sdp_coincidence}
\normalfont
In the four cases we tested, the numerical results for $\mathcal{E}_{\text{SDP,1}}$ (Eqs.~\eqref{eq:psd_boundary_original} and \eqref{eq:error-optimisation-2} from Ref.~\cite{chen2024}) and $\mathcal{E}_{\text{SDP,2}}$ (Phase 1) are identical within solver precision, so here we refer to them collectively as $\mathcal{E}_{\text{SDP}}$. However, it is not known whether they coincide for all quantum states.
\end{remark}

\subsection{Calculation and Verification}

In Cases 1--3, the scalar parameter $p \in [0, 1]$ in Eqs.~\eqref{eq:case1_state}--\eqref{eq:case3_state} serves as a known state-preparation (or mixing) parameter that defines a continuous family of known quantum states $\rho(p)$. For each fixed and known state $\rho(p)$, the task is to simultaneously measure two fixed, mutually incompatible observables $X_1$ and $X_2$ ($[X_1, X_2] \neq 0$) on a single copy of $\rho(p)$ and determine the optimal simultaneous measurement error $\mathcal{E} = \epsilon_1^2 + \epsilon_2^2 = \mathrm{Tr}(Q)$ (with weight matrix $W = I_2$).

\subsubsection{\textbf{Case 1. Three-dimensional mixed state}}
This case utilizes the mixed-state model formulated in Eq.~(19) of Ref.~\cite{chen2024}. Its density matrix $\rho(p)$ is regulated by the known mixing parameter $p \in [0, 1]$, and the non-commuting target observables $X_1$ and $X_2$ are explicitly defined as:
\begin{equation}
\label{eq:case1_state}
\begin{gathered}
    \rho(p) = \begin{bmatrix} \frac{p}{2} & 0 & 0 \\ 0 & 1-p & 0 \\ 0 & 0 & \frac{p}{2} \end{bmatrix}, \\
    X_1 = \begin{bmatrix} 0 & 1 & 0 \\ 1 & 0 & 1 \\ 0 & 1 & 0 \end{bmatrix}, \quad
    X_2 = \begin{bmatrix} 0 & -i & 0 \\ i & 0 & -i \\ 0 & i & 0 \end{bmatrix}.
\end{gathered}
\end{equation}

\begin{figure}[htbp]
    \centering
    \includegraphics[width=0.55\textwidth]{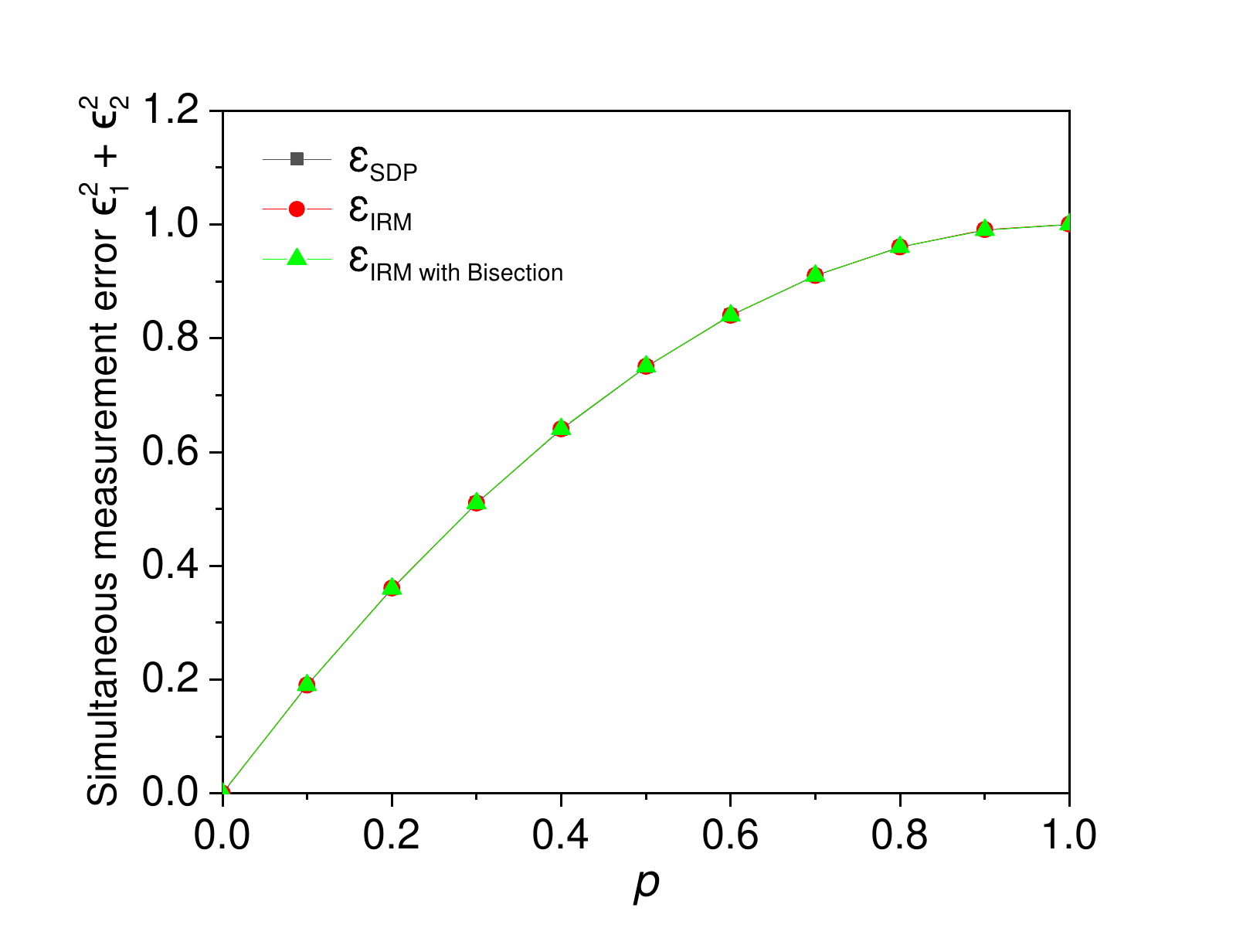}
    \caption{\textbf{Simultaneous measurement error $\epsilon_1^2 + \epsilon_2^2$ for two observables $X_1$ and $X_2$ on state $\rho(p)$ with different $p$, where $X_1$, $X_2$, and $\rho(p)$ are given in Eq.~\eqref{eq:case1_state}.} Here $\mathcal{E}_{\text{SDP}}$ represents the convex SDP relaxation bound, while $\mathcal{E}_{\text{IRM with Bisection}}$ and $\mathcal{E}_{\text{IRM}}$ represent the physically realizable approximation errors (achievable bounds) obtained from the dual-structure IRM with Bisection and the pure IRM algorithms, respectively.}
    \label{fig:eq19_results}
\end{figure}

As shown in Fig.~\ref{fig:eq19_results}, the relaxation bound $\mathcal{E}_{\text{SDP}}$ obtained using our algorithm aligns well with the results in Fig.~2 of Ref.~\cite{chen2024}. After implementing both rank reduction algorithms (IRM with Bisection and pure IRM), the resulting physically realizable achievable bounds $\mathcal{E}_{\text{IRM with Bisection}}$ and $\mathcal{E}_{\text{IRM}}$ overlap very closely with the SDP bound $\mathcal{E}_{\text{SDP}}$. By the sandwiched inequality in Eq.~\eqref{eq:sandwich_bounds} ($\mathcal{E}_{\text{SDP}} \le \mathcal{E}^* \le \mathcal{E}_{\text{IRM with Bisection}}$), this coincidence numerically certifies both the global optimality of the constructed low-rank POVM measurement scheme and the tightness of the pure SDP relaxation bound for this mixed-state system \cite{chen2024, nurdin2024a}.

\subsubsection{\textbf{Case 2. Four-dimensional mixed state}}
This case evaluates the four-dimensional mixed-state model specified in Case A, Section S4 of Ref.~\cite{chen2024supp}. The density matrix $\rho(p)$ and target observables $X_1, X_2$ are explicitly defined as:
\begin{equation}
\label{eq:case2_state}
\begin{gathered}
    \rho(p) = \frac{1}{3} \begin{bmatrix} 1-p & 0 & 0 & 0 \\ 0 & 1 & 0 & 0 \\ 0 & 0 & 1+p & 0 \\ 0 & 0 & 0 & 0 \end{bmatrix}, \\
    X_1 = \begin{bmatrix} 1 & 0 & 0 & 0 \\ 0 & 1 & 0 & \frac{1}{2} \\ 0 & 0 & -2 & 0 \\ 0 & \frac{1}{2} & 0 & 0 \end{bmatrix}, \quad
    X_2 = \begin{bmatrix} 0 & 1 & 0 & 0 \\ 1 & 0 & 1 & 0 \\ 0 & 1 & 0 & -\frac{3}{2} \\ 0 & 0 & -\frac{3}{2} & 0 \end{bmatrix}.
\end{gathered}
\end{equation}
This case is utilized to evaluate the optimal physical error tradeoff of simultaneous measurement for two non-commuting observables in a four-dimensional quantum system.

\begin{figure}[htbp]
    \centering
    \includegraphics[width=0.55\textwidth]{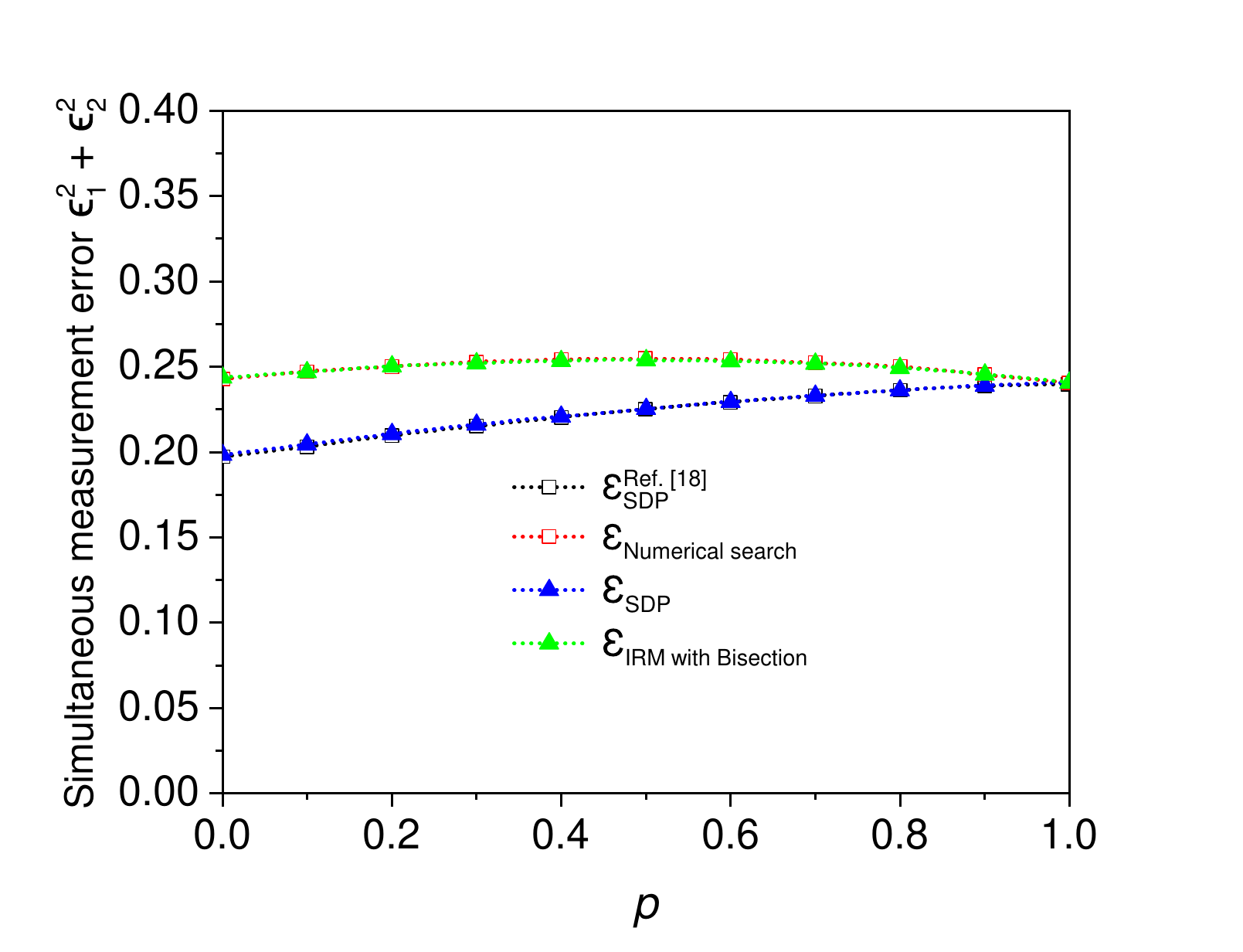}
    \caption{\textbf{Simultaneous measurement error $\epsilon_1^2 + \epsilon_2^2$ for two observables $X_1$ and $X_2$ on state $\rho(p)$ with different $p$, where $X_1$, $X_2$, and $\rho(p)$ are given in Eq.~\eqref{eq:case2_state}.} Here data of $\mathcal{E}_{\text{SDP}}^{\text{Ref.~\cite{chen2024supp}}}$ and $\mathcal{E}_{\text{Numerical search}}$ are extracted from Fig.~S1 in Ref.~\cite{chen2024supp} using the software Origin, where $\mathcal{E}_{\text{SDP}}^{\text{Ref.~\cite{chen2024supp}}}$ was calculated through the SDP relaxation in Eqs.~\eqref{eq:psd_boundary_original} and \eqref{eq:error-optimisation-2} \cite{chen2024}. $\mathcal{E}_{\text{SDP}}$ represents our Phase 1 SDP bound, while $\mathcal{E}_{\text{IRM with Bisection}}$ represents the physically realizable approximation error (achievable bound) obtained from the dual-structure \textsf{IRM with Bisection} algorithm.}
    \label{fig:s4a_results}
\end{figure}

As illustrated in Fig.~\ref{fig:s4a_results}, for $p < 1$, the pure SDP relaxation bounds $\mathcal{E}_{\text{SDP}}$ and $\mathcal{E}_{\text{SDP}}^{\text{Ref.~\cite{chen2024supp}}}$ (the approximation error extracted from Fig. S1 in \cite{chen2024supp}) lie below the physically realizable curve because the pure SDP scheme drops the rank constraints and does not fully satisfy the exact factorization definition required to construct a valid POVM and decoder, resulting in a loose bound. In contrast, our algorithm enforces the rank constraints so that the constructed POVM and decoding matrices always conform to their definitions. Consequently, the physically realizable achievable bound $\mathcal{E}_{\text{IRM with Bisection}}$ computed by our algorithm closely matches the brute-force numerical search result $\mathcal{E}_{\text{Numerical search}}$ from Fig.~S1 in Ref.~\cite{chen2024supp}, recovering the tightest known physically realizable error curve.

\subsubsection{\textbf{Case 3. Designed pure state and its numerical analysis}}
Based on Section S5 in Ref.~\cite{chen2024supp}, the optimal error tradeoff for pure states can be directly calculated through mathematical analysis. To verify the applicability and performance of the algorithms proposed in this work, we design a parameterized pure state $|\psi(p)\rangle = \begin{bmatrix}\sqrt{p}, & 0, & \sqrt{1-p}\end{bmatrix}^T$ indexed by the state parameter $p \in [0, 1]$. Its density matrix $\rho(p) = |\psi(p)\rangle\langle\psi(p)|$ and target observables are given by:
\begin{equation}
\label{eq:case3_state}
\begin{gathered}
    \rho(p) = \begin{bmatrix} p & 0 & \sqrt{p(1-p)} \\ 0 & 0 & 0 \\ \sqrt{p(1-p)} & 0 & 1-p \end{bmatrix}, \\
    X_1 = \frac{1}{\sqrt{2}} \begin{bmatrix} 0 & 1 & 0 \\ 1 & 0 & 1 \\ 0 & 1 & 0 \end{bmatrix}, \quad
    X_2 = \frac{1}{\sqrt{2}} \begin{bmatrix} 0 & -i & 0 \\ i & 0 & -i \\ 0 & i & 0 \end{bmatrix}.
\end{gathered}
\end{equation}

\begin{figure}[htbp]
    \centering
    \includegraphics[width=0.55\textwidth]{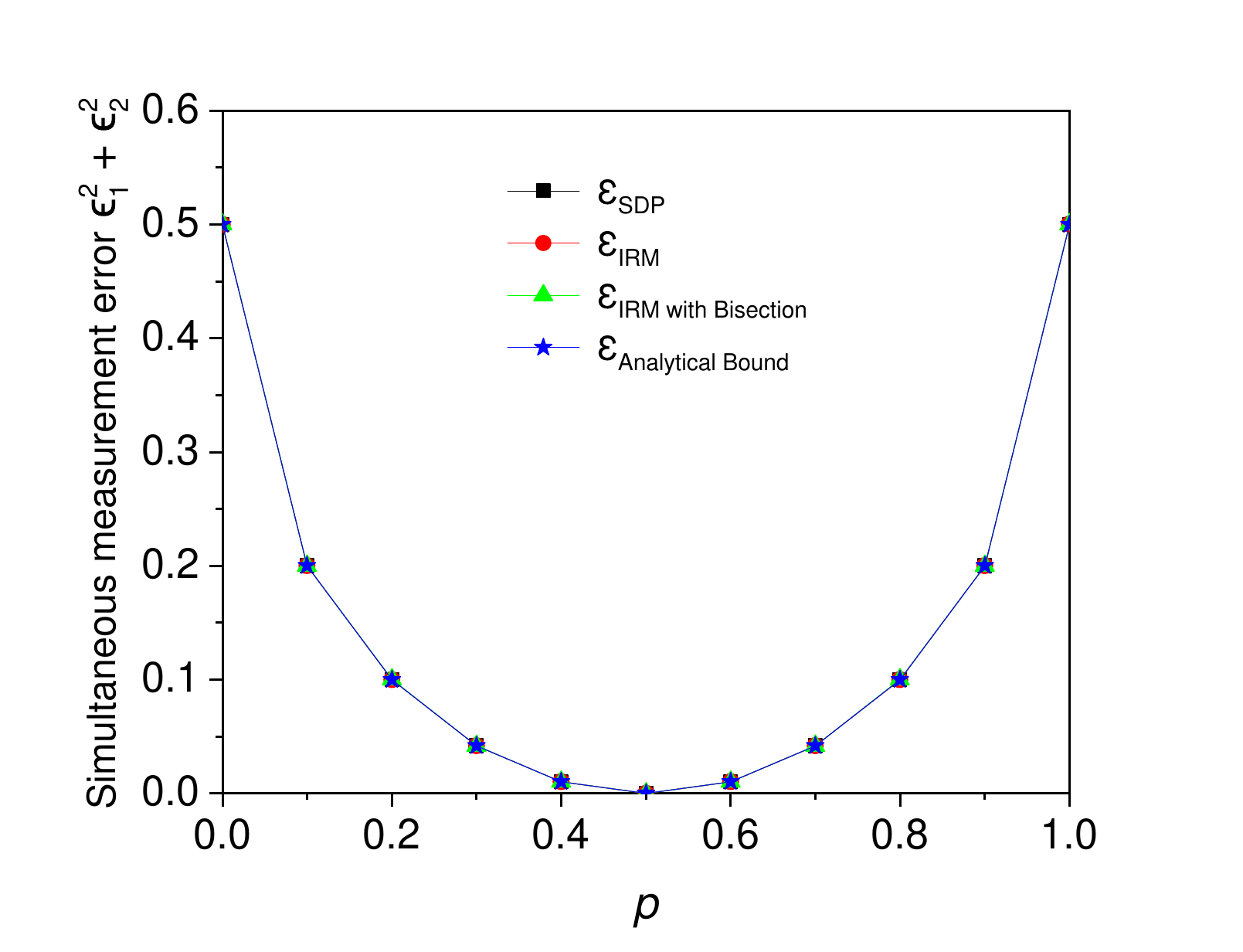}
    \caption{\textbf{Simultaneous measurement error $\epsilon_1^2 + \epsilon_2^2$ for two observables $X_1$ and $X_2$ on state $\rho(p)$ with different $p$, where $X_1$, $X_2$, and $\rho(p)$ are given in Eq.~\eqref{eq:case3_state}.} Here $\mathcal{E}_{\text{SDP}}$ represents the SDP relaxation bound, $\mathcal{E}_{\text{Analytical Bound}}$ is calculated based on the analytical scheme in Ref.~\cite{chen2024supp} for pure states, and $\mathcal{E}_{\text{IRM with Bisection}}$ and $\mathcal{E}_{\text{IRM}}$ represent the physically realizable approximation errors (achievable bounds) obtained from the dual-structure IRM with Bisection and the pure IRM algorithms, respectively.}
    \label{fig:pure_state_results}
\end{figure}

As shown in Fig.~\ref{fig:pure_state_results}, based on the theory in Ref.~\cite{chen2024supp}, we analytically computed the minimum error for this case as $\mathcal{E}_{\text{Analytical Bound}} = \frac{1}{2}\left(\alpha - \sqrt{\alpha^2 - \beta^2}\right)$, where $\alpha = (\Delta X_1)^2 + (\Delta X_2)^2$ and $\beta = i\langle\psi(p)|[X_1, X_2]|\psi(p)\rangle$. The SDP relaxation bound $\mathcal{E}_{\text{SDP}}$ is perfectly consistent with the analytical result $\mathcal{E}_{\text{Analytical Bound}}$, supporting the analytical scheme presented in Ref.~\cite{chen2024supp} for pure states. In addition, numerical computations demonstrate that the physically realizable achievable bounds $\mathcal{E}_{\text{IRM}}$ and $\mathcal{E}_{\text{IRM with Bisection}}$ generated by our two algorithms seamlessly match the exact analytical solution $\mathcal{E}_{\text{Analytical Bound}}$ across the entire range of $p$, certifying global optimality and the tightness of SDP relaxation bound for this case.

\subsubsection{\textbf{Case 4. Saturable parameterized mixed state}}
While Cases 1--3 focus on the simultaneous measurement of general non-commuting observables, our framework also provides a direct numerical tool for investigating the saturability of the quantum Cram\'er-Rao bound (QCRB) in multiparameter quantum estimation \cite{helstrom1969, holevo2011, chen2024, nurdin2024a,nurdin2024b}. Specifically, for a parameterized quantum state $\rho_{\bm{\theta}} \in \mathbb{C}^{d \times d}$ with unknown parameter vector $\bm{\theta} = (\theta_1, \dots, \theta_n)^T \in \mathbb{R}^n$, the covariance matrix $V = \mathrm{Cov}(\hat{\bm{\theta}})$ of any locally unbiased estimator $\hat{\bm{\theta}}$ at the single-copy level ($\nu = 1$) is fundamentally bounded by the QCRB \cite{helstrom1969, paris2009}:
\begin{equation}
    V = \mathrm{Cov}(\hat{\bm{\theta}}) \ge F_Q^{-1},
    \label{eq:qcrb_case4}
\end{equation}
where $F_Q \in \mathbb{R}^{n \times n}$ is the quantum Fisher information matrix (QFIM) with elements $(F_Q)_{jk} = \frac{1}{2}\mathrm{Tr}(\rho_{\bm{\theta}}\{L_{\theta_j}, L_{\theta_k}\})$, and $L_{\theta_j}$ denotes the symmetric logarithmic derivative (SLD) operator with respect to $\theta_j$ satisfying the Lyapunov differential equation $\partial_{\theta_j}\rho_{\bm{\theta}} = \frac{1}{2}(L_{\theta_j} \rho_{\bm{\theta}} + \rho_{\bm{\theta}} L_{\theta_j})$. To see the precise relation between the approximation error matrix $Q$ in Eq.~\eqref{eq:p1_qjk} and the covariance bound in Eq.~\eqref{eq:qcrb_case4}, note that for any locally unbiased estimator $\hat{\bm{\theta}}(i)$ satisfying $\sum_{i=1}^m (\hat{\theta}_j(i) - \theta_j)\mathrm{Tr}(\rho_{\bm{\theta}} M_i) = 0$ and $\sum_{i=1}^m (\hat{\theta}_j(i) - \theta_j)\mathrm{Tr}(\partial_{\theta_k}\rho_{\bm{\theta}} M_i) = \delta_{jk}$ \cite{holevo2011, chen2024, nurdin2024a}, expressing the centered parameter estimates via the SLD decoding coefficients $f_k(i)$ as $\hat{\theta}_j(i) - \theta_j = \sum_{k=1}^n (F_Q^{-1})_{jk} f_k(i)$ implies that the operator estimators $R_k = \sum_{i=1}^m f_k(i) M_i$ satisfy $\frac{1}{2}\mathrm{Tr}(\rho_{\bm{\theta}}\{R_k, L_{\theta_l}\}) = (F_Q)_{kl}$. Setting the target observables in Problem~\ref{prob:sim_measurement} to be the SLD operators ($X_j = L_{\theta_j}$) on $\rho = \rho_{\bm{\theta}}$, the real part of $Q_{kl}$ in Eq.~\eqref{eq:p1_qjk} evaluates to $\mathrm{Re}(Q_{kl}) = \sum_{i=1}^m f_k(i) f_l(i)\mathrm{Tr}(\rho_{\bm{\theta}} M_i) - (F_Q)_{kl}$. Multiplying both sides by $F_Q^{-1}$ directly yields the exact covariance relation \cite{watanabe2011, chen2024}:
\begin{equation}
    V = F_Q^{-1} + F_Q^{-1} \mathrm{Re}(Q) F_Q^{-1}
    \label{eq:cov_q_relation}
\end{equation}
(equivalently, $V = F_Q^{-1} + F_Q^{-1} Q F_Q^{-1}$). Consequently, $Q$ directly quantifies the excess estimation error above the QCRB caused by the mutual incompatibility of the SLD operators, and the single-copy multiparameter QCRB in Eq.~\eqref{eq:qcrb_case4} is saturable ($V = F_Q^{-1}$) if and only if there exists a physically realizable POVM and decoder such that the observable approximation error vanishes: $\mathcal{E} = \mathrm{Tr}(Q) = 0$ (equivalent to $\mathrm{Re}(Q)=0$ since $Q \geq 0$). In fact, in this case  $\mathcal{E} = \mathrm{Tr}(WQ) = 0$ for all real $W > 0$ that is of the same dimension as $Q$.

To test this, we evaluate the two-parameter quantum mixed-state model formulated in Example~1 of Ref.~\cite{nurdin2024a}, for which Ref.~\cite{nurdin2024a,nurdin2024b} has theoretically proven that the single-copy QCRB is strictly saturable. The system is defined on a three-level qutrit Hilbert space $\mathcal{H}=\mathbb{C}^3$ and is parameterized by $\bm{\theta}=(\theta_1, \theta_2)$ within the open parameter set $\Theta=(0,1)\times(0,1)$ \cite{nurdin2024a}. The non-full-rank density matrix $\rho_{\bm{\theta}}$, its partial derivative matrices with respect to both parameters, and the defining Lyapunov equations for the SLD operators $X_j = L_{\theta_j}$ ($j=1,2$) are given below:
\begin{equation}
\label{eq:case4_state}
\begin{gathered}
    \rho_{\bm{\theta}} = \begin{bmatrix} |d|^2(1-\theta_1) & 0 & f_1(\bm{\theta}) \\ 0 & \theta_1 & 0 \\ \overline{f_1(\bm{\theta})} & 0 & (1-\theta_1)(1-|d|^2) \end{bmatrix}, \\
    \frac{\partial\rho_{\bm{\theta}}}{\partial\theta_1} = \begin{bmatrix} -|d|^2 & 0 & f_2(\bm{\theta}) \\ 0 & 1 & 0 \\ \overline{f_2(\bm{\theta})} & 0 & -(1-|d|^2) \end{bmatrix}, \quad
    \frac{\partial\rho_{\bm{\theta}}}{\partial\theta_2} = \begin{bmatrix} 0 & 0 & f_3(\bm{\theta}) \\ 0 & 0 & 0 \\ \overline{f_3(\bm{\theta})} & 0 & 0 \end{bmatrix}, \\
    f_1(\bm{\theta}) = (1-\theta_1)d\sqrt{1-|d|^2}e^{i\phi(\bm{\theta})}, \quad \phi(\bm{\theta}) = c_1\theta_1 + c_2\theta_2, \\
    f_2(\bm{\theta}) = d\sqrt{1-|d|^2}\left(-1 + ic_1(1-\theta_1)\right)e^{i\phi(\bm{\theta})}, \\
    f_3(\bm{\theta}) = ic_2(1-\theta_1)d\sqrt{1-|d|^2}e^{i\phi(\bm{\theta})}, \\
    \partial_{\theta_j} \rho_{\bm{\theta}} = \frac{1}{2}(L_{\theta_j} \rho_{\bm{\theta}} + \rho_{\bm{\theta}} L_{\theta_j}) \quad (j=1,2),
\end{gathered}
\end{equation}
where $d$ is a complex constant satisfying $0 < |d| < 1$, and $c_1, c_2$ are non-zero real constants \cite{nurdin2024a}. In this work, the constant $d$ is fixed at $0.5$, while the phase coupling coefficients are set to $c_1 = 1.0$ and $c_2 = 1.0$.

It should be noted that the estimation parameters $\theta_1$ and $\theta_2$ must be restricted to the open interval $(0, 1.0)$. When evaluated at boundary values such as $\theta_1 = 1.0$, the linear terms $(1-\theta_1)$ vanish, causing the non-full-rank mixed state to collapse into a singular pure state and completely lose its dependency on $\theta_2$. Such scenarios directly induce severe rank deficiency in QFIM, causing algebraic singularities that render the SLD operators ill-defined.

\begin{figure}[htbp]
    \centering
    \begin{minipage}[t]{0.48\textwidth}
        \centering
        \includegraphics[width=\textwidth]{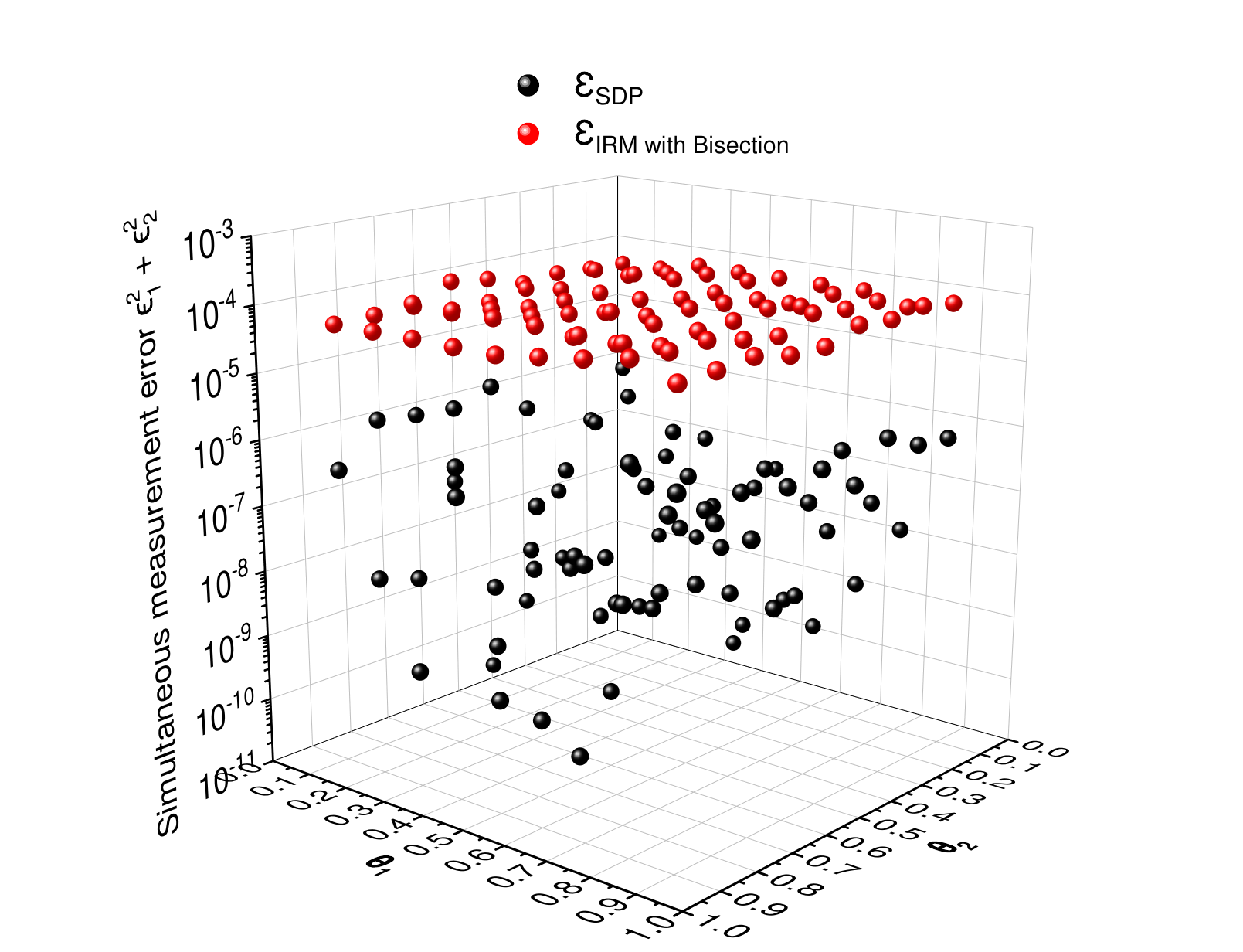}
        \par\vspace{2pt}{\footnotesize (a) Bisection threshold $10^{-4}$ (full grid)}
    \end{minipage}
    \hfill
    \begin{minipage}[t]{0.48\textwidth}
        \centering
        \includegraphics[width=\textwidth]{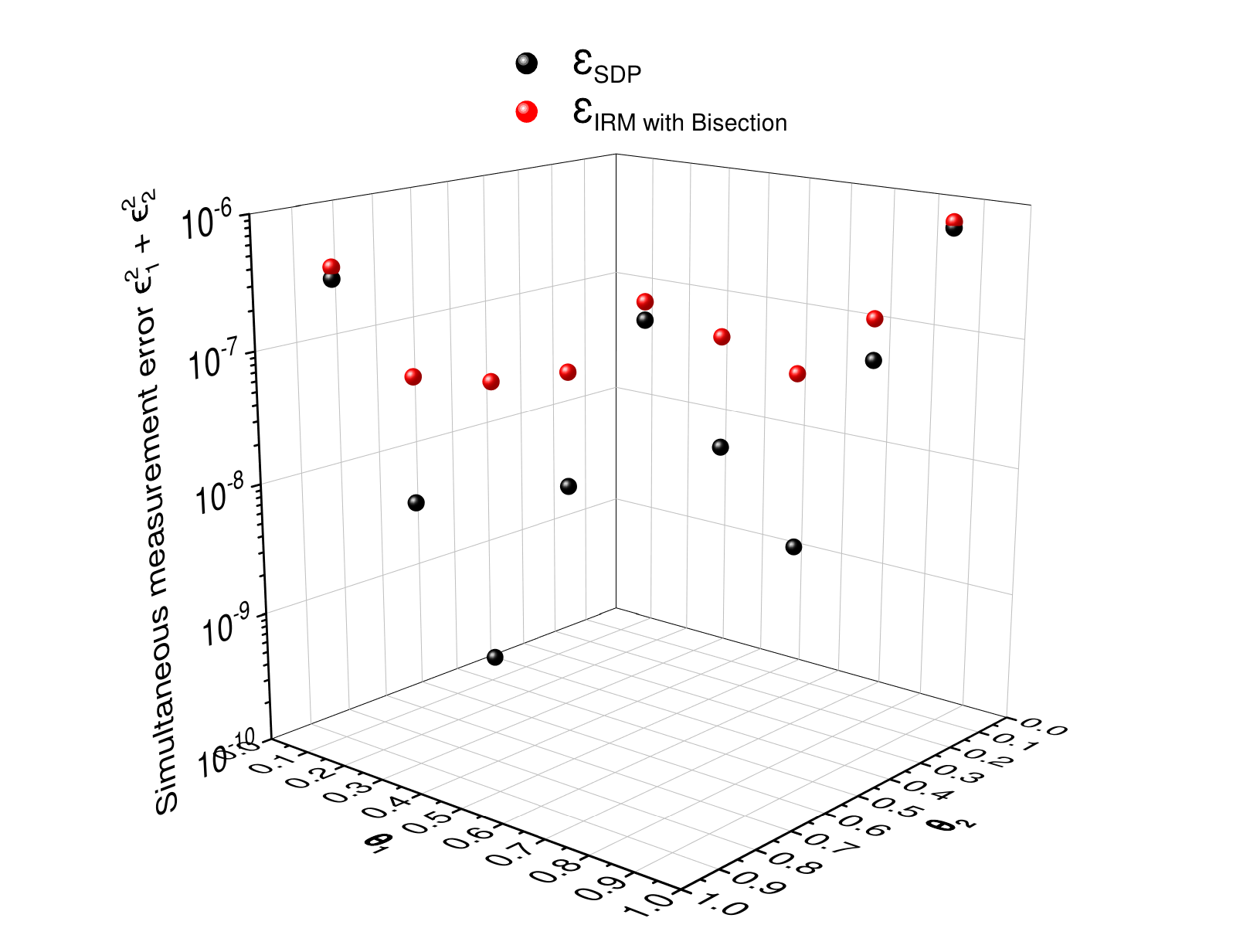}
        \par\vspace{2pt}{\footnotesize (b) Bisection threshold $10^{-6}$ (nine points)}
    \end{minipage}
    \caption{\textbf{Simultaneous measurement error $\epsilon_1^2 + \epsilon_2^2$ for the SLD operators $L_{\theta_1}, L_{\theta_2}$ on state $\rho_{\bm{\theta}}$ with different $\theta_{1}$ and $\theta_{2}$ values, where $L_{\theta_j}$ and $\rho_{\bm{\theta}}$ are given in Eq.~\eqref{eq:case4_state}.} (a) Results across the full parameter grid with outer bisection stopping threshold $10^{-4}$, where $\mathcal{E}_{\text{SDP}} \in [10^{-11}, 10^{-6}]$ and $\mathcal{E}_{\text{IRM with Bisection}} \sim 10^{-5}\text{--}10^{-4}$. (b) Results across nine anti-diagonal parameter points $(\theta_1, \theta_2) = (0.1, 0.9), (0.2, 0.8), \dots, (0.9, 0.1)$ with the outer bisection stopping threshold tightened to $10^{-6}$, showing that $\mathcal{E}_{\text{IRM with Bisection}}$ correspondingly drops to the $10^{-7}\text{--}10^{-6}$ level.}
    \label{fig:example1_results}
\end{figure}

As illustrated in Fig.~\ref{fig:example1_results}(a), the computed SDP bound $\mathcal{E}_{\text{SDP}}$ across the $9 \times 9$ parameter grid lies within the range of $10^{-11}$ to $10^{-6}$, which reflects the default interior-point termination tolerance of the MOSEK solver ($\sim 10^{-8}$) combined with the numerical conditioning of the SLD operators on the support subspace as $(1-\theta_1)$ varies. When the outer bisection stopping threshold is set to $10^{-4}$ in Fig.~\ref{fig:example1_results}(a), the physically realizable achievable bound $\mathcal{E}_{\text{IRM with Bisection}}$ converges to the order of $10^{-5}$ to $10^{-4}$. To verify that this $\sim 10^{-4}$ magnitude is governed solely by the user-selected bisection stopping tolerance rather than any true gap between our physically realizable bound and the SDP bound, we performed an additional calculation across nine representative parameter pairs $(\theta_1, \theta_2) \in \{(0.1, 0.9), (0.2, 0.8), \dots, (0.9, 0.1)\}$ with the outer bisection stopping threshold tightened to $10^{-6}$. As shown in Fig.~\ref{fig:example1_results}(b), under the $10^{-6}$ threshold, $\mathcal{E}_{\text{IRM with Bisection}}$ correspondingly drops by two orders of magnitude to the $10^{-7}$--$10^{-6}$ level, closely approaching $\mathcal{E}_{\text{SDP}}$. Furthermore, we emphasize the metrological distinction between the observable approximation error $\mathcal{E} = \mathrm{Tr}(WQ)$ and the parameter estimation covariance $V = \mathrm{Cov}(\hat{\bm{\theta}})$. While this approximation error matrix $Q$ converges to zero within our numerical stopping tolerance, this does not mean that the total covariance matrix $V$ of the unbiased parameter estimator is zero or small (as $F_Q^{-1}$ itself is strictly positive). Rather, $\mathcal{E} \to 0$ signifies that the excess approximation noise vanishes and the total estimation covariance saturates its QCRB physical limit ($V = F_Q^{-1}$), which is fully consistent with the theoretical proof of single-copy QCRB saturability for this model in Theorem~1 of Ref.~\cite{nurdin2024b}.

\subsection{Comparative Analysis of Algorithmic Variants and Rank-Reduction Mechanics}

To evaluate our dual-structure IRM with Bisection architecture against established rank-constrained methods, we conducted comparative experiments in Case 1 and Case 3 between IRM with Bisection and the standard penalty-weighted pure IRM algorithm of Ref.~\cite{sun2017} (both initialized with the high-quality starting point generated by Phases 1--4), focusing on the following aspects:

\begin{enumerate}
    \item \textbf{Computational Efficiency:} When initialized with the identical high-quality starting point provided by operator joint optimization (Phases 1--4), both algorithms successfully converge to the exact same low-rank manifold. For Case 1, Table~\ref{tab:case1_rank_resources} shows shorter rank-reduction time for IRM with Bisection at seven of the eleven values of $p$, and for pure IRM at the other four. This indicates that although IRM with Bisection introduces an outer bisection search, the high-quality starting point and warm-start strategy enable the inner projection layer to converge rapidly, sustaining the framework's overall high efficiency \cite{fazel2003}.
    \item \textbf{Controllability of Accuracy:} The convergence of the penalty-weighted pure IRM algorithm relies heavily on tuning internal penalty factors \cite{sun2017}, which can sacrifice objective precision or lead to divergence on complex constraint surfaces \cite{bertsekas1999}. Conversely, the IRM with Bisection framework avoids penalty factor tuning and enforces a deterministic gap threshold ($\text{gap} = |\mathcal{E}_{\text{high}} - \mathcal{E}_{\text{low}}| < \text{threshold}$) in the outer loop as a rigid termination criterion \cite{boyd2004, recht2010}. This provides users with an intuitive regulatory mechanism.
    \item \textbf{Crucial Role of the Starting Point and Residual Absorption:} Because rank-constrained optimization is non-convex, directly applying standard IRM \cite{sun2017} without a well-structured starting point frequently stalls at high ranks. The residual matrix $\Delta$ ($\Delta\mathbb{J}=0$) introduced in Phase 2 absorbs residuals among the basic operators during the alternating iterations without affecting the estimator, establishing a high-quality starting point that significantly improves the success of subsequent rank reduction \cite{sun2017, jain2013}. Meanwhile, the projection operator in Phase 5 eliminates redundant eigenvalues in the lifted space through targeted null-space penalization \cite{sun2017, bertsekas1999}. This synergy enables our algorithm to reproduce the physical bounds given by brute-force search in Ref.~\cite{chen2024supp}, strictly overcoming the loose SDP relaxation in \textbf{Case 2}, and numerically certifying the tightness of the SDP relaxation in all other cases considered.
\end{enumerate}

In conclusion, the computational results of the proposed algorithm across all four cases align closely with theoretical expectations and literature baselines. Comparative experiments further confirm that combining our starting-point generation scheme with the outer bisection loop improves rank-reduction convergence and offers direct precision controllability with a computational cost that varies across the tested values of $p$.

\section{Conclusion}
In this paper, we investigated the simultaneous measurement of non-commuting observables via a non-convex rank-constrained optimization problem and proposed a six-stage algorithmic framework. By implementing trace minimization and introducing a residual absorption matrix, our method establishes a high-quality starting point that significantly improves the success of subsequent rank reduction. By strictly enforcing the physical feasibility and rank constraints so that the constructed POVM and decoder always conform to their definitions, our framework overcomes the conservatism of unachievable convex SDP relaxation bounds and provides tight achievable bounds on the minimum measurement error. Across four quantum cases, our numerical results certify the global optimality and tightness of pure SDP bounds in Cases 1, 3, and 4, while in Case 2---where the pure SDP relaxation does not fully satisfy the POVM factorization definition and yields a loose bound---our method constructs a valid POVM and recovers the true physical error tradeoff. Comparative experiments between the dual-structure IRM with Bisection algorithm and the pure IRM algorithm further demonstrate that the outer bisection loop enables direct control over accuracy with a competitive computational time.

\clearpage
\section*{APPENDIX}
\noindent\textbf{Case 1 computational data and UNSW Katana HPC specifications.}
We report Case 1 (Eq.~(19) of Ref.~\cite{chen2024}) as a representative example.
The 22 jobs were executed on the UNSW Katana high-performance computing (HPC) cluster. Katana is a shared computational cluster located on campus at UNSW that has been designed to provide easy access to computational resources for groups working with non-sensitive data, providing a flexible compute environment where users can run jobs that would not be possible or practical on their desktop or laptop. Running on a Rocky Linux~8 operating system managed by the OpenPBS job scheduler, the cluster contains nearly 12,000 CPU cores, 186 GPU cards (H200, GH200, A100, V100, L40S, RTX Pro 6000), and 26~PB of disk storage (for full system specifications, see the official Katana documentation at \texttt{https://docs.restech.unsw.edu.au/\allowbreak using\_katana/\allowbreak about\_katana/}, last accessed 30 November 2026). In our computations, each submitted PBS job requested 8 CPU cores and 16~GB of memory, and was executed in MATLAB R2024b with MOSEK configured to use up to 8 threads.
For $p=0$, the Phase 1 relaxation bound was $c=0.10$; for $p>0$, it was $\lambda\mathcal{E}_{\mathrm{SDP,2}}$, with $\lambda$ starting at 1.25 and increasing by 0.25 when a new starting point was needed.
Both methods used the same final $c$ or $\lambda$ at each $p$.
Phase 2 performed 400 alternating iterations per relaxation attempt.

\noindent Before matrix reconstruction, the three residuals
$r_{1}=\left\| Z_{1} - F_{\text{opt}}^T \tilde{M}_{\text{opt}} F_{\text{opt}} \right\|$,
$r_{2}=\left\| Z_{1} - (Z_{2} + \Delta_{\text{opt}}) F_{\text{opt}} \right\|$, and
$r_{3}=\left\| (Z_{2} + \Delta_{\text{opt}}) - F_{\text{opt}}^T \tilde{M}_{\text{opt}} \right\|$
were all below $10^{-2}$ for every reported run.
The reported rank decisions are consistent with the numerical threshold $10^{-6}$, with success at
$\operatorname{rank}(W_1)\leq 6$ and $\operatorname{rank}(W_2)\leq 27$.
The current iteration caps are 25 outer bisection steps with up to 50 inner rank projections per step, and 1000 projections for pure IRM.
The bisection loop also stops when its error interval is narrower than $10^{-4}$.
Pure IRM started with penalty weight 1 and multiplied it by 1.01 after each iteration for $p=0.0$--$0.9$; its separately rerun $p=1.0$ job used 1.02.

\begin{table}[!htbp]
\centering
\caption{Case 1 rank-reduction results. $t_{\rm rank}$ is Phase 5 time, and $t_{\rm total}$ is the MATLAB elapsed time through Phase 5, both in seconds. $N_{\rm out}$ counts bisection steps and $N_{\rm rank}$ counts all Phase 5 rank-reduction iterations. CPU and memory are the Katana job-report \emph{Used} values (cores and GB) for the entire job.}
\label{tab:case1_rank_resources}
\normalsize
\setlength{\tabcolsep}{5pt}
\renewcommand{\arraystretch}{1.05}
\begin{tabular}{@{}c c r r r r r r@{}}
\hline
$p$ & $c$ or $\lambda$ & $t_{\rm rank}$ & $t_{\rm total}$ & $N_{\rm out}$ & $N_{\rm rank}$ & CPU & Memory \\
\hline
\multicolumn{8}{@{}l}{\textit{IRM with Bisection}}\\
0.0 & $c=0.10$       &  593.55 &  762.83 & 11 &  70 & 2.83 & 4.26 \\
0.1 & $\lambda=2.75$ & 1902.86 & 4904.12 & 12 & 177 & 1.73 & 3.28 \\
0.2 & $\lambda=1.25$ & 1024.83 & 1211.81 & 10 & 107 & 2.95 & 4.26 \\
0.3 & $\lambda=1.25$ &  942.07 & 1098.51 & 11 & 117 & 3.01 & 4.96 \\
0.4 & $\lambda=1.50$ &  936.63 & 1188.06 & 12 & 154 & 2.78 & 3.20 \\
0.5 & $\lambda=1.25$ & 1591.59 & 1785.94 & 11 & 168 & 3.01 & 4.30 \\
0.6 & $\lambda=1.50$ & 1238.20 & 1644.26 & 13 & 157 & 2.70 & 4.22 \\
0.7 & $\lambda=2.00$ & 1006.98 & 1719.76 & 14 & 151 & 2.40 & 3.78 \\
0.8 & $\lambda=1.25$ &  473.77 &  573.79 & 12 &  88 & 2.69 & 2.84 \\
0.9 & $\lambda=1.25$ &  638.93 &  735.17 & 12 & 109 & 3.54 & 3.31 \\
1.0 & $\lambda=1.25$ &  465.41 &  566.11 & 12 &  85 & 3.49 & 2.75 \\
\hline
\multicolumn{8}{@{}l}{\textit{Pure IRM}}\\
0.0 & $c=0.10$       &  388.92 &  560.31 & -- &  48 & 2.54 & 4.25 \\
0.1 & $\lambda=2.75$ & 1355.11 & 4099.78 & -- & 170 & 1.82 & 3.78 \\
0.2 & $\lambda=1.25$ & 1370.87 & 1525.37 & -- & 175 & 2.75 & 4.13 \\
0.3 & $\lambda=1.25$ & 1263.34 & 1371.33 & -- & 226 & 2.89 & 4.18 \\
0.4 & $\lambda=1.50$ & 1352.69 & 1612.58 & -- & 235 & 2.75 & 3.89 \\
0.5 & $\lambda=1.25$ & 1710.53 & 1880.69 & -- & 230 & 2.89 & 3.16 \\
0.6 & $\lambda=1.50$ & 1474.12 & 1897.12 & -- & 182 & 2.82 & 4.28 \\
0.7 & $\lambda=2.00$ &  909.28 & 1634.16 & -- & 142 & 2.28 & 3.63 \\
0.8 & $\lambda=1.25$ &  710.49 &  810.26 & -- & 126 & 3.54 & 2.68 \\
0.9 & $\lambda=1.25$ &  741.26 &  841.63 & -- & 133 & 2.75 & 3.00 \\
1.0 & $\lambda=1.25$ &  385.44 &  556.36 & -- &  51 & 2.62 & 2.96 \\
\hline
\end{tabular}
\end{table}
\clearpage


\end{document}